\documentclass[letterpaper,12pt]{article}
\usepackage[T1]{fontenc}
\usepackage[utf8]{inputenc}
\usepackage{lmodern}
\usepackage{amsmath,amssymb,amsthm}
\usepackage{enumitem}
\usepackage{booktabs}
\usepackage{tikz}
\usepackage{float}
\usepackage[textwidth=160mm,textheight=230mm,centering,footskip=10mm]{geometry}
\usepackage[authoryear,round]{natbib}
\usepackage[colorlinks=true,linkcolor=blue,citecolor=blue,urlcolor=blue]{hyperref}
\usepackage{microtype}
\usepackage{needspace}
\hypersetup{pdftitle={Justified Envy from Rejected Applicants in Teacher Assignment},
  pdfsubject={Stability, teacher optimality, and justified envy after hiring},
  pdfkeywords={Matching; Teacher assignment; Deferred acceptance; Justified envy}}
\renewcommand{\baselinestretch}{1.51}
\setlist[enumerate]{label=(\roman*),leftmargin=2em,itemsep=2pt,topsep=4pt}
\makeatletter
\def\thm@space@setup{\thm@preskip=\baselineskip \thm@postskip=\thm@preskip}
\makeatother
\newtheorem{proposition}{Proposition}
\newtheorem{theorem}{Theorem}
\newtheorem{corollary}{Corollary}
\newtheorem{lemma}{Lemma}
\theoremstyle{definition}
\newtheorem{definition}{Definition}
\newtheorem{remark}{Remark}
\newtheorem{example}{Example}
\newtheorem*{veblentheorem}{Veblen's theorem}
\newtheorem*{topkisresult}{\citet[Corollary~2.7.1(a)]{Topkis1998}}
\newcommand{\DAI}{\mathrm{DA}^{I}}
\newcommand{\DAS}{\mathrm{DA}^{S}}
\newcommand{\card}[1]{\lvert #1\rvert}
\newcommand{\env}{J\text{-justified-envy}}
\begin{document}

\hypersetup{pageanchor=false}
\begin{titlepage}
\begingroup
\renewcommand{\baselinestretch}{1.15}\selectfont
\title{Justified Envy from Rejected Applicants\\in Teacher Assignment}
\author{Makoto Kuramochi\thanks{Graduate School of International Management, Yokohama City University, 22-2 Seto, Kanazawa-ku, Yokohama 236-0027, Japan. E-mail address: \href{mailto:kuramochi.km@gmail.com}{\nolinkurl{kuramochi.km@gmail.com}}.}
\and Yuta Nakamura\thanks{Corresponding author. School of Economics and Business Administration, Yokohama City University, 22-2 Seto, Kanazawa-ku, Yokohama 236-0027, Japan. E-mail address: \href{mailto:y_naka@yokohama-cu.ac.jp}{\nolinkurl{y_naka@yokohama-cu.ac.jp}}.}}
\date{December 18, 2026}
\maketitle
\thispagestyle{empty}
\begin{abstract}
We study the assignment of teachers to schools after hiring. Incumbents and newly hired teachers must all be assigned, while rejected applicants stay outside the assignment but may have higher priority than assigned teachers. Stability is imposed among the assigned teachers, and teacher-proposing deferred acceptance is the only stable and teacher-optimal rule. We ask when this rule also minimizes, among stable matchings, rejected applicants' justified envy, measured by the number of pairs formed by a rejected applicant and an assigned teacher whom the applicant outranks. As a preliminary result, we show that teacher-proposing deferred acceptance maximizes the number of such pairs and school-proposing deferred acceptance minimizes it. We then characterize the school priorities and capacities under which teacher-proposing deferred acceptance minimizes rejected applicants' justified envy at every preference profile. The condition in this characterization is strictly weaker than the acyclicity condition of \citet{Ergin2002} applied to teachers and rejected applicants together. Under unit capacities, the condition reduces to a simple requirement on pairs of schools, namely that, whenever a rejected applicant is ranked between two teachers at one school, the other school ranks the two teachers in the same order.
\end{abstract}

\endgroup
\end{titlepage}
\hypersetup{pageanchor=true}

\section{Introduction}\label{sec:intro}

Hiring teachers and assigning them to schools are distinct decisions. A central authority may select new teachers through an examination and interview, then place them alongside incumbents using school-specific priorities. For example, Japanese, French, and Spanish procedures separate hiring from assignment in this way.\footnote{The Tokyo Metropolitan Board of Education distinguishes selection, registration on an appointment candidate list, and subsequent appointment in its published recruitment process \citep{tokyoRecruitment}. In French secondary education, newly tenured teachers obtain their first permanent post through the same national transfer procedure as incumbents \citep{CombeEtAl2022}. In Spain, teachers are hired through competitive examinations convened by each education administration \citep[arts.~3.1 and~17.2]{RD2007}, and the candidates who pass must take part in the same state-wide transfer competition as incumbent teachers to obtain their first permanent post \citep[art.~13]{RD2010}.} An applicant excluded at the hiring stage may nevertheless outrank an incumbent or a newly hired teacher (henceforth, newcomer) at the school to which that teacher is assigned. Can an assignment rule respect priorities among employed teachers while also addressing the justified envy of rejected applicants?

Stability in the standard sense, defined over the whole market of incumbents, newcomers, rejected applicants, and schools, cannot in general be satisfied when teachers, who consist of incumbents and newcomers, must remain employed. To see this, suppose that there were no separate hiring stage and that all teachers and applicants entered one matching market. Stability would then not keep a teacher, say an incumbent, employed. Indeed, if teachers and applicants together outnumber seats and the incumbent is ranked last at every school, then assigning her, in order to keep her employed, leaves another teacher or applicant unassigned who has justified envy toward her, so no stable matching assigns her. More generally, the set of unassigned teachers is the same at every stable matching under standard assumptions \citep{Roth1986}, so selecting another stable matching cannot remedy the exclusion.

We respect the real-world process in which the teachers to be assigned (consisting of incumbents and newcomers) are determined first, and therefore give up imposing stability over the whole market. In particular, we focus on the assignment stage that follows the hiring decision, in which incumbents and newcomers are assigned together. We then consider stability only between the employed teachers and the schools, excluding rejected applicants. If, as in Spain and France,\footnote{\label{fn:caps}See \citet[art.~10.1.c]{RD2007}, \citet[art.~13]{Arrete2025}, and \citet[art.~L325-37]{CGFP2022}.} the number of incumbents and newcomers does not exceed the total number of seats, and if every teacher prefers every school to remaining unassigned, then a stable matching exists at which every employed teacher is assigned. Moreover, the teacher-proposing deferred acceptance algorithm of \citet{GaleShapley1962} finds the stable matching that every teacher weakly prefers to every other stable matching. Consequently, stability and teacher optimality characterize teacher-proposing deferred acceptance, which we denote $\DAI$ \citep{GaleShapley1962,RothSotomayor1990}.

Our model adds rejected applicants to the standard two-sided matching model between schools with multiple seats and employed teachers, who consist of incumbents and newcomers. A rejected applicant is an applicant who was not hired in the hiring process that precedes the assignment stage under our study, so the set of rejected applicants is determined in advance. Each school's priority order nevertheless ranks them together with the employed teachers, so that it records the priority that a rejected applicant would have at the school, although this priority is used only to evaluate the applicant's justified envy, not to assign seats.

We make two assumptions. First, we assume that the number of incumbents and newcomers equals the total number of seats. This assumption represents a situation in which it has already been decided that incumbents and newcomers are employed and that rejected applicants are not assigned. Under this assumption, a matching is stable if no seat is left empty while some teacher prefers it, and no employed teacher has justified envy toward another employed teacher, that is, prefers the other teacher's school and outranks her there. Second, we assume that every rejected applicant prefers every school to remaining unassigned. Hence a rejected applicant has justified envy toward an assigned teacher, whether an incumbent or a newcomer, exactly when the teacher's school ranks the rejected applicant above the teacher.

Under these assumptions, eliminating rejected applicants' justified envy means selecting a matching with no such applicant--teacher pair. However, $\DAI$ eliminates rejected applicants' justified envy at every preference profile only if every employed teacher outranks every rejected applicant at every school, a restrictive case in which the hiring decision leaves no envy to resolve.

We therefore study \emph{minimality}, which requires minimizing, among stable matchings, the number of pairs formed by a rejected applicant and an assigned teacher whom the applicant outranks. We show that $\DAI$ maximizes this number over the stable matchings, whereas the school-proposing deferred acceptance rule, $\DAS$, minimizes it. Teacher optimality and minimality are therefore compatible at a profile exactly when the number of pairs formed by a rejected applicant and an assigned teacher whom the applicant outranks is the same at all stable matchings. Equality of these numbers is weaker than equality of matchings, because $\DAI$ can be minimal while differing from $\DAS$. We also show that a common priority order over the teachers is a simple sufficient condition for compatibility at every profile, because the stable matching is then unique. Beyond this case the stable set can contain several matchings, and the question is which priority structures make teacher optimality compatible with minimality.

Our main result characterizes the compatibility of teacher optimality and minimality at every preference profile by a condition on school priorities and capacities alone. The condition concerns cycles along which teachers could move between schools. A \emph{priority cycle} consists of schools $s_1,\ldots,s_n$ and teachers $i_1,\ldots,i_n$ such that teacher $i_\ell$ leaves $s_\ell$ and enters $s_{\ell+1}$, with $s_{n+1}:=s_1$, and, at every school on the cycle, the entering teacher outranks the departing one. Two further requirements make such a cycle an obstruction to the compatibility of teacher optimality and minimality.

First, at some school on the cycle, a rejected applicant is ranked between the entering and the departing teacher, so that moving the teachers along the cycle removes an envy pair at that school. Second, at each school $s_\ell$ on the cycle, the $q_{s_\ell}-1$ seats other than the one taken by the entering teacher can be filled by distinct teachers who do not move and who outrank the departing teacher there, so that after the teachers move along the cycle the departing teacher has no justified envy at her former school, as stability of the resulting matching requires. The absence of a cycle satisfying the two requirements is a weaker condition than the acyclicity condition of \citet{Ergin2002} applied to teachers and rejected applicants together.

We prove that $\DAI$ satisfies minimality if and only if no cycle with the two requirements exists. Thus a rule satisfying stability, optimality, and minimality exists if and only if no such cycle exists, and the rule is then $\DAI$. Under unit capacities the second requirement, on the $q_{s_\ell}-1$ seats other than the one taken by the entering teacher, is void, and the condition reduces to the absence of a priority reversal between two schools, in which a rejected applicant is ranked between two teachers at one school while another school ranks the two teachers in the opposite order.

Our results answer two questions. The first question is whether teacher optimality increases rejected applicants' envy at a given preference profile. Since $\DAS$ and $\DAI$ give the smallest and the largest envy counts among stable matchings, comparing the two outcomes answers this question. The second question, which arises before preferences are reported, is whether the authority can retain teacher optimality without increasing rejected applicants' envy at any profile that teachers may report. The absence of a cycle with the two requirements answers this question, because the two requirements involve only priorities and capacities. Moreover, since stability and teacher optimality imply strategy-proofness for teachers \citep{DubinsFreedman1981,Roth1982}, $\DAI$ combines strategy-proofness with minimality when no such cycle exists. When teacher optimality and minimality are incompatible, we also show that there is still a unique stable minimizer that every teacher weakly prefers to every other stable minimizer.\footnote{Section~\ref{sec:results} states this selection, and Appendix~\ref{app:lattice} derives it from the lattice structure of the envy counts.}

\subsection{Related literature}\label{subsec:literature}

Minimizing the number of blocking pairs is computationally hard when stable matchings may fail to exist or when stability is relaxed for another requirement. In the marriage problem with incomplete preference lists, finding a maximum-cardinality matching with the fewest blocking pairs is NP-hard \citep{BiroManloveMittal2010}. In a model of teacher assignment in which each teacher specializes in two subjects and a stable matching need not exist, finding a matching with the fewest blocking pairs is NP-hard as well \citep{CechlarovaEtAl2016}.

In school choice, the minimization of justified envy is studied subject to Pareto efficiency for students, since no mechanism selects a fair and Pareto-efficient matching at every profile \citep[Lemma~3]{BalinskiSonmez1999}. \citet{Kesten2010} proposes the efficiency-adjusted deferred acceptance mechanism, which Pareto dominates deferred acceptance and violates only the priorities of consenting students, and \citet{ACPRT2020} show that, under unit capacities, top trading cycles is justified-envy minimal among Pareto-efficient and strategy-proof mechanisms when mechanisms are compared by inclusion of their sets of blocking pairs. Related results include those of \citet{DoganEhlers2021,DoganEhlers2022} and \citet{KwonShorrer2026}.\footnote{Matchings in which no agent, assigned or not, has justified envy are studied by \citet{WuRoth2018}, \citet{Yokoi2020}, and \citet{KamadaKojima2017,KamadaKojima2024}.}

In our model, the rejected applicants are not to be assigned and stability is imposed only among the employed teachers, so the rejected applicants' justified envy can remain, and the agents with justified envy are outside the assignment market. Our minimization is over the stable matchings, which form a finite nonempty set, and $\DAS$ minimizes the envy count of every rejected applicant at every school simultaneously. The question is therefore not whether a minimizer exists but when teacher optimality also attains these minima.

Justified envy can be counted in several ways. We count pairs formed by a rejected applicant and an assigned teacher, with equal weights. \citet{DoganEhlers2021} count blocking pairs, or the students involved in blocking pairs, and study Pareto improvements over deferred acceptance that are minimally unstable among efficient assignments. \citet{DoganEhlers2022} also treat the comparison method itself as a primitive. \citet{KwonShorrer2026} record justified envy by triplets of an envious agent, an envied agent, and a school; our count is their triplet count with unit weights, restricted to triplets whose envious agent is a rejected applicant. In teacher assignment with incumbents, \citet{Pereyra2013} and \citet{CombeEtAl2022} compare sets of priority violations by inclusion rather than by count, and in school choice \citet{dur2019school} take as given which priority violations are permitted.

Our priority characterization is related to \citet{Ergin2002}, who combines priority cycles and capacity restrictions to characterize efficiency of deferred acceptance, and to \citet{haeringer2009constrained}, who characterize the priority structures under which the stable matching is unique. We characterize invariance of envy counts, which permits multiple stable matchings. Our cycle yields a cycle in the sense of \citet{Ergin2002} on teachers and rejected applicants together.
In addition, under unit capacities, such a cycle exists if and only if there is an Ergin cycle whose middle agent is a rejected applicant and whose other two agents are teachers. Hence Ergin-acyclicity implies our condition, and our condition is strictly weaker (Section~\ref{subsec:characterization}).

The protection of incumbents goes back to the house allocation problem with existing tenants of \citet{AbdulkadirogluSonmez1999}, in which every existing tenant is guaranteed a house at least as good as the one she occupies, and newcomers have no such guarantee. \citet{Pereyra2013} and \citet{CombeEtAl2022} carry this protection to teacher assignment. \citet{Pereyra2013} studies teacher-optimal assignments subject to minimizing inappropriate claims when incumbents keep the right to their current schools, and \citet{CombeEtAl2022} study teacher reassignment with initial positions. 
Unlike these studies, we do not require each incumbent to be assigned to a school she ranks at least as highly as her current school. We require only that every teacher, whether an incumbent or a newcomer, be assigned to some school. Moreover, hiring is taken as given, and the justified envy evaluated is that of the rejected applicants.

\bigskip

Section~\ref{sec:model} presents the model and the limits of eliminating rejected applicants' envy. Section~\ref{sec:results} studies minimality and the stable set. Section~\ref{sec:main} presents the main results. Section~\ref{sec:conclusion} concludes. Appendix~\ref{app:proofs} contains the proofs, and Appendix~\ref{app:lattice} the lattice results.

\section{Model}\label{sec:model}

Let $S$ be a finite nonempty set of schools. Each school $s$ has a positive integer capacity $q_s$, and $C:=\sum_{s\in S}q_s$ is total capacity. Let $I$ be the finite set of \emph{teachers} to be assigned. The set $I$ consists of \emph{incumbents}, employed before the latest hiring process, and \emph{newcomers}, hired in that process. Let $J$ be the finite set of \emph{rejected applicants}, disjoint from $I$. Rejected applicants receive no assignment; they enter the model only to evaluate justified envy. Let $K:=I\cup J$ be the set of all agents. We assume
\begin{equation}\label{eq:balance}
 \card{I}=C.
\end{equation}
Condition~\eqref{eq:balance} means that the number of teachers equals the total number of seats, that is, it represents a situation in which the decision to employ incumbents and newcomers has already been made and rejected applicants are not to be employed.
Throughout, $i$ denotes a generic teacher, $j$ a generic rejected applicant, and $k$ a generic agent in $K$.

Let $s_0$ denote no school assignment. Each member of $K$ has a strict preference order over $S\cup\{s_0\}$ that ranks every school above $s_0$. We write $\succ_i$ for the order of teacher $i$, and $s\succsim_i s'$ if $s\succ_i s'$ or $s=s'$. Let $\mathcal P$ be the set of all profiles ${\succ_I}:=(\succ_i)_{i\in I}$ in which every teacher ranks every school above $s_0$. Rejected applicants' rankings among schools are immaterial: they receive $s_0$ and prefer every school to $s_0$.
Each school $s$ has a strict priority order $>_s$ over $K$, and we write ${>_S}:=(>_s)_{s\in S}$. Every teacher in $I$ is acceptable to every school. Throughout, $I$, $J$, capacities, and school priorities are fixed, while a rule is evaluated over every profile in the set  $\mathcal P$ of teachers' preferences.

A \emph{matching} is a map $\mu:I\to S\cup\{s_0\}$ satisfying $\card{\mu^{-1}(s)}\leq q_s$ for all $s\in S$, where $\mu^{-1}(s)$ is the set of teachers assigned to $s$. Let $\mathcal M$ be the set of matchings. A \emph{matching rule} is a map $f:\mathcal P\to\mathcal M$. A matching is a \emph{full assignment} if every teacher is assigned to a school. By the balance condition~\eqref{eq:balance}, a full assignment $\mu$ fills every seat, that is, $\sum_{s\in S}\card{\mu^{-1}(s)}=\card{I}=C=\sum_{s\in S}q_s$ and $\card{\mu^{-1}(s)}\leq q_s$ for every $s\in S$, so $\card{\mu^{-1}(s)}=q_s$ for every $s\in S$.

We use both versions of \emph{deferred acceptance} \citep{GaleShapley1962}. In \emph{teacher-proposing deferred acceptance}, teachers apply in preference order and each school tentatively retains the highest-priority teachers who have applied to it, up to capacity. Teachers who are not retained continue applying until no further application is possible. In \emph{school-proposing deferred acceptance}, schools offer their seats in priority order, replacing declined offers until their seats are held or their lists are exhausted; each teacher retains her most preferred offer. Write $\DAI$ and $\DAS$ for the respective rules. Both procedures operate only on $I$, using school priorities restricted to $I$, and rejected applicants never participate.

\subsection{Axioms}\label{subsec:axioms}

Because all schools and teachers are acceptable, individual rationality is automatic. Stability combines non-wastefulness with no justified envy among assigned teachers.

\begin{definition}\label{def:stable}
A matching $\mu$ is \emph{stable} at $\succ_I$ if:
\begin{enumerate}
\item There are no $i\in I$ and $s\in S$ with $s\succ_i\mu(i)$ and $\card{\mu^{-1}(s)}<q_s$.
\item There are no $i_1,i_2\in I$ with $\mu(i_2)\in S$, $i_1>_{\mu(i_2)}i_2$, and $\mu(i_2)\succ_{i_1}\mu(i_1)$.
\end{enumerate}
A rule satisfies \emph{stability} if its outcome is stable at every profile.
\end{definition}

Conditions (i) and (ii) are non-wastefulness and no justified envy within $I$, respectively. Every stable matching is a full assignment. Indeed, if some teacher were unassigned, then fewer than $C=\card{I}$ seats would be occupied, so some school $s$ would have an unfilled seat. Since the unassigned teacher prefers $s$ to $s_0$, this would violate~(i).

Optimality evaluates teacher welfare within the stable matchings.
\begin{definition}\label{def:optimal}
At $\succ_I$, a matching $\mu$ \emph{Pareto dominates} $\nu$ if $\mu(i)\succsim_i\nu(i)$ for every $i\in I$ and $\mu(i)\succ_i\nu(i)$ for some $i\in I$. A rule $f$ satisfies \emph{optimality} if no matching stable at $\succ_I$ Pareto dominates $f(\succ_I)$, for every ${\succ_I}\in\mathcal P$.
\end{definition}

The two deferred acceptance rules select the opposite extremes of the stable set. For every ${\succ_I}\in\mathcal P$, both $\DAI(\succ_I)$ and $\DAS(\succ_I)$ are stable at $\succ_I$, and every matching $\mu$ stable at $\succ_I$ satisfies
\begin{equation}\label{eq:teacher-extremes}
 \DAI(\succ_I)(i)\succsim_i\mu(i)\succsim_i\DAS(\succ_I)(i)
 \qquad(i\in I).
\end{equation}
The first comparison is the teacher optimality of $\DAI$ \citep{GaleShapley1962}. The second is the teacher pessimality of $\DAS$: under responsive preferences the college admissions model reduces to its related marriage market \citep[Lemma~1]{RothSotomayor1989}, $\DAS$ yields the school-optimal stable matching \citep[Theorem~5.8]{RothSotomayor1990}, and the school-optimal stable matching is the worst stable matching for every teacher \citep[Corollary~5.30]{RothSotomayor1990}. In the same way, $\DAS$ is school-optimal and $\DAI$ is school-pessimal.

By the teacher optimality of $\DAI$, no stable matching Pareto dominates $\DAI(\succ_I)$, whereas $\DAI(\succ_I)$ Pareto dominates every other matching stable at $\succ_I$. Hence, together with stability, optimality (Definition~\ref{def:optimal}) singles out  $\DAI$.

\begin{proposition}[\citealp{GaleShapley1962}; {\citealp[Corollary~5.9]{RothSotomayor1990}}]\label{prop:DA}
A matching rule satisfies stability and optimality if and only if it is $\DAI$.
\end{proposition}

Rejected applicants are outside the stability requirement of Definition~\ref{def:stable}. Their justified envy is evaluated separately using their positions in school priorities.
\begin{definition}\label{def:envy}
Let $\mu$ be a matching. A rejected applicant $j$ has \emph{justified envy} toward a teacher $i$ at $\mu$ if $\mu(i)\in S$ and $j>_{\mu(i)}i$. The pair $(j,i)$ is then called a \emph{$\env$ pair} at $\mu$. The set of $\env$ pairs at $\mu$ is
\begin{equation}\label{eq:envy}
 E(\mu):=\{(j,i)\in J\times I:\mu(i)\in S\text{ and }j>_{\mu(i)}i\}.
\end{equation}
The matching $\mu$ is \emph{$\env$-free} if $E(\mu)=\varnothing$. A rule satisfies \emph{$\env$-freeness} if its outcome is $\env$-free at every profile.
\end{definition}

We do not impose the usual preference requirement for justified envy. Instead, we assume that it holds automatically, that is, we assume that every rejected applicant $j$ receives $s_0$ and prefers every school, in particular $\mu(i)$, to $s_0$.
A rejected applicant can have justified envy toward any assigned teacher, whether an incumbent or a newcomer. Thus $\env$-freeness concerns the justified envy of rejected applicants toward the assigned teachers, whereas stability excludes justified envy among the assigned teachers.

\subsection{The limits of eliminating rejected applicants' envy}\label{subsec:elimination}
Stability can be incompatible with eliminating rejected applicants' justified envy even in a small market.

\begin{example}\label{ex:elimination}
There are two schools, each with one seat, two teachers $i_1$ and $i_2$, and a rejected applicant $j$. Priorities and preferences are
\[
\begin{array}{r@{\;:\;}l@{\qquad}r@{\;:\;}l}
 >_{s_1}&i_1>i_2>j,&\succ_{i_1}&s_1\succ s_2,\\
 >_{s_2}&i_1>j>i_2,&\succ_{i_2}&s_2\succ s_1.
\end{array}
\]
Teacher-proposing deferred acceptance assigns $i_1$ to $s_1$ and $i_2$ to $s_2$, which is each teacher's top-ranked school. Applicant $j$ outranks $i_2$ at $s_2$, so $(j,i_2)\in E(\DAI(\succ_I))$. The other full assignment is unstable since $i_1$ prefers $s_1$ to $s_2$ and outranks the occupant $i_2$ of $s_1$. Since every stable matching is full, $\DAI(\succ_I)$ is the unique stable matching, and no stable matching is $\env$-free.
\end{example}

The following condition characterizes elimination at every preference profile when stability and optimality are required.
\Needspace{7\baselineskip}
\begin{proposition}\label{prop:elimination}
The following statements are equivalent:
\begin{enumerate}
\item $i>_s j$ for every $i\in I$, $j\in J$, and $s\in S$.
\item $\DAI$ satisfies $\env$-freeness.
\item A rule satisfying stability, optimality, and $\env$-freeness exists.
\end{enumerate}
\end{proposition}
\begin{proof}
\emph{(i)$\Rightarrow$(ii).} Under~(i), $j>_s i$ fails for all $i\in I$, $j\in J$, and $s\in S$, so $E(\mu)=\varnothing$ for every matching $\mu$, and~(ii) holds.

\emph{(ii)$\Rightarrow$(i).} Suppose that~(i) fails; we show that~(ii) fails. There exist $s\in S$, $i\in I$, and $j\in J$ such that $i>_s j$ fails, hence $j>_s i$. Since $q_s\geq1$ and $\card{I}=C$, there exists a full assignment $\mu$ with $\mu(i)=s$: place $i$ at $s$ and the other $\card{I}-1$ teachers in the remaining $C-1$ seats. Let each teacher rank her school under $\mu$ first and the other schools in any strict order, all above $s_0$; the resulting profile $\succ_I$ lies in $\mathcal P$. Each school receives exactly $q_s$ first applications, so every first application is accepted and $\DAI(\succ_I)=\mu$. As $\mu(i)=s$ and $j>_s i$, $(j,i)\in E(\mu)$, so~(ii) fails.

\emph{(ii)$\Leftrightarrow$(iii).} If~(ii) holds, $\DAI$ satisfies the three axioms in~(iii) by Proposition~\ref{prop:DA}. If~(iii) holds, the rule satisfying the three axioms is $\DAI$ by Proposition~\ref{prop:DA}, so~(ii) holds.
\end{proof}

Proposition~\ref{prop:elimination} shows that $\DAI$ satisfies $\env$-freeness only in the restrictive case in which every teacher outranks every rejected applicant at every school. In this case, no rejected applicant has justified envy at any matching, so the hiring decision leaves no envy to resolve.

\section{Optimality versus minimality}\label{sec:results}

We now replace elimination by minimization. A stable minimizer exists at every profile because the stable set is finite, since $I$ and $S$ are finite, and nonempty. The issue is whether a stable minimizer can also be optimal for teachers.

\begin{definition}\label{def:minimality}
A rule $f$ satisfies \emph{$\env$ minimality}, or simply \emph{minimality}, if
\[
 \card{E(f(\succ_I))}\leq\card{E(g(\succ_I))}
\]
for every stable rule $g$ and every ${\succ_I}\in\mathcal P$.
Equivalently,
\begin{equation}\label{eq:minimality-matchings}
 \card{E(f(\succ_I))}\leq\card{E(\nu)}
 \qquad\text{for every }{\succ_I}\in\mathcal P\text{ and every matching }\nu\text{ stable at }\succ_I.
\end{equation}
\end{definition}

By the definition of justified envy (Definition~\ref{def:envy}), a teacher $i$ with $\mu(i)\in S$ is envied by exactly the rejected applicants ranked above her at $\mu(i)$. Thus, for every full assignment $\mu$,
\begin{equation}\label{eq:count}
 \card{E(\mu)}=\sum_{i\in I}\card{\{j\in J:j>_{\mu(i)}i\}}.
\end{equation}
If $j>_s i_1$ and $i_1>_s i_2$, then $j>_s i_2$. Hence the sets of applicants ranked above the teachers at a school are nested along its priority order:
\begin{equation}\label{eq:nesting}
 i_1>_s i_2\quad\Longrightarrow\quad\{j\in J:j>_s i_1\}\subseteq\{j\in J:j>_s i_2\}.
\end{equation}

The inclusion in~\eqref{eq:nesting} is strict exactly when $i_1>_s j>_s i_2$ for some rejected applicant $j$. Indeed, if the inclusion is strict, then some $j\in J$ belongs to the set on the right but not to the set on the left, so $j>_s i_2$ holds and $j>_s i_1$ fails, and hence $i_1>_s j$. Conversely, if $i_1>_s j>_s i_2$ for some $j\in J$, then $j$ belongs to the set on the right but not to the set on the left.

The following example shows that a matching rule satisfying stability, optimality, and minimality may fail to exist.
\begin{example}\label{ex:conflict}
There are two schools, each with one seat, two teachers $i_1$ and $i_2$, and two rejected applicants $j_1$ and $j_2$. Let
\[
\begin{array}{r@{\;:\;}l@{\qquad}r@{\;:\;}l}
 >_{s_1}&i_2>j_1>j_2>i_1,&\succ_{i_1}&s_1\succ s_2,\\
 >_{s_2}&i_1>i_2>j_1>j_2,&\succ_{i_2}&s_2\succ s_1.
\end{array}
\]
Consider the two full assignments $\mu$ and $\nu$ shown in the table below.
\begin{center}
\begin{tabular}{lccc}
\toprule
Assignment & Teacher $i_1$ & Teacher $i_2$ & $\card{E}$\\
\midrule
$\mu=\DAI(\succ_I)$ & $s_1$ (ranked first) & $s_2$ (ranked first) & $2$\\
$\nu=\DAS(\succ_I)$ & $s_2$ (ranked second) & $s_1$ (ranked second) & $0$\\
\bottomrule
\end{tabular}
\end{center}
Under $\mu$, each teacher receives her top-ranked school, so no teacher prefers another school. Under $\nu$, each school holds its highest-priority teacher in $I$, so no teacher outranks the occupant of the school she prefers. Both matchings fill every seat and are stable. Moreover, $\mu=\DAI(\succ_I)$ because every first application is accepted, and $\nu=\DAS(\succ_I)$ because every first offer is retained. Furthermore, we have
\[
 E(\mu)=\{(j_1,i_1),(j_2,i_1)\},\qquad E(\nu)=\varnothing.
\]
Then, stability and optimality require $\mu$ by Proposition~\ref{prop:DA}, whereas stability and minimality require $\nu$, the only stable matching with the smaller count. Hence no rule satisfies all three axioms.
\end{example}

The conflict between optimality and minimality always runs as in Example~\ref{ex:conflict}, where $\DAI$ has the larger count than $\DAS$. To see this, for each rejected applicant $j$ and school $s$, let
\begin{equation}\label{eq:coordinate}
 E_{j,s}(\mu):=\{(j,i)\in E(\mu):\mu(i)=s\}=\{(j,i):i\in\mu^{-1}(s),\ j>_s i\}
\end{equation}
be the set of pairs of $E(\mu)$ formed by $j$ and a teacher assigned to $s$.\footnote{The second expression follows from the definition~\eqref{eq:envy} of $E(\mu)$, since $(j,i)\in E(\mu)$ with $\mu(i)=s$ means $j>_s i$.} Each pair $(j,i)\in E(\mu)$ has $\mu(i)\in S$ and lies in $E_{j,s}(\mu)$ for exactly one $s$, namely $s=\mu(i)$. The sets $E_{j,s}(\mu)$, $(j,s)\in J\times S$, partition $E(\mu)$, so
\[
 \card{E(\mu)}=\sum_{s\in S}\sum_{j\in J}\card{E_{j,s}(\mu)},
\]
and the inner sum, $\sum_{j\in J}\card{E_{j,s}(\mu)}=\sum_{i\in\mu^{-1}(s)}\card{\{j\in J:j>_s i\}}$, is the part of $\card{E(\mu)}$ contributed by the teachers assigned to $s$.

\begin{proposition}\label{prop:extrema}
For every ${\succ_I}\in\mathcal P$, every matching $\mu$ stable at $\succ_I$, and every $(j,s)\in J\times S$,
\begin{equation}\label{eq:bounds}
 \card{E_{j,s}(\DAS(\succ_I))}
 \leq\card{E_{j,s}(\mu)}
 \leq\card{E_{j,s}(\DAI(\succ_I))}.
\end{equation}
Thus $\DAS$ minimizes and $\DAI$ maximizes the number of $\env$ pairs over the stable matchings, at every applicant--school pair and in total.
\end{proposition}

To see why the bounds~\eqref{eq:bounds} hold, consider a matching $\nu$ stable at $\succ_I$ and a teacher who moves from her school under $\DAI(\succ_I)$ to another school under $\nu$. By the teacher optimality of $\DAI$, she strictly prefers her former school. Stability of $\nu$ therefore requires every teacher assigned to her former school under $\nu$ to outrank her. By the nesting property~\eqref{eq:nesting}, replacing a teacher at a school $s$ by a higher-priority teacher weakly reduces every applicant's count at $s$. The same argument compares any stable matching with $\DAS(\succ_I)$.

The following corollary is an immediate consequence of Proposition~\ref{prop:extrema}.

\begin{corollary}\label{cor:invariance}
Fix ${\succ_I}\in\mathcal P$. The following statements are equivalent:
\begin{enumerate}
\item $\card{E(\DAI(\succ_I))}\leq\card{E(\mu)}$ for every matching $\mu$ stable at $\succ_I$.
\item $\card{E_{j,s}(\mu)}=\card{E_{j,s}(\nu)}$ for every $(j,s)\in J\times S$ and all matchings $\mu,\nu$ stable at $\succ_I$.
\item $\card{E(\DAI(\succ_I))}=\card{E(\DAS(\succ_I))}$.
\end{enumerate}
\end{corollary}

Statement~(i) of Corollary~\ref{cor:invariance} is the compatibility of optimality with minimality at $\succ_I$, which means that $\DAI(\succ_I)$ has the smallest envy count among the stable matchings. Statement~(ii) is the invariance, across the stable matchings, of the count $\card{E_{j,s}(\cdot)}$ of every applicant $j$ at every school $s$. Minimality concerns only the total count, yet compatibility is equivalent to the invariance of every count $\card{E_{j,s}(\cdot)}$. This equivalence holds because, by Proposition~\ref{prop:extrema}, $\DAS(\succ_I)$ has the smallest and $\DAI(\succ_I)$ the largest value of every count $\card{E_{j,s}(\cdot)}$ among the stable matchings, so the two totals agree only if every count agrees, and every stable matching then has the same counts. We ask for which priorities and capacities $\DAI$ attains the minimum of $\card{E(\cdot)}$ over the stable matchings at every profile.

\begin{remark}\label{rem:counts-matchings}
Equality of envy counts and equality of matchings are different requirements. Statement~(iii) of Corollary~\ref{cor:invariance} compares $\DAI(\succ_I)$ and $\DAS(\succ_I)$ only through their envy counts. The two matchings themselves may differ, so minimality of $\DAI$ does not mean $\DAI=\DAS$. Example~\ref{ex:constant} below gives a profile at which both counts equal $2$, so that $\DAI$ is minimal, while the two deferred acceptance outcomes differ.
\end{remark}

\begin{remark}\label{rem:minimizer}
Among the stable matchings minimizing the envy count, there is a unique matching $\mu^*$ that every teacher weakly prefers to every other minimizer. Thus minimality permits a teacher-best selection without aggregating teachers' preferences. The matching $\mu^*$ equals $\DAI(\succ_I)$ exactly when the conditions in Corollary~\ref{cor:invariance} hold. Appendix~\ref{app:lattice} establishes the existence and uniqueness of $\mu^*$ and the underlying lattice structure.
\end{remark}

\section{Main results}\label{sec:main}

This section presents the main results. Section~\ref{subsec:sufficient} gives two simple sufficient conditions for minimality of $\DAI$, which serve as benchmarks. Section~\ref{subsec:characterization} characterizes, through priorities and capacities, the structures under which $\DAI$ satisfies minimality. Section~\ref{subsec:constant} gives a class of priorities, those with constant applicant counts, under which $\DAI$ satisfies minimality. Section~\ref{subsec:unit} specializes the characterization to unit capacities.

\subsection{Simple sufficient conditions}\label{subsec:sufficient}

Two restrictions on priorities make $\DAI$ minimal for elementary reasons. The first is condition~(i) of Proposition~\ref{prop:elimination}: every teacher outranks every rejected applicant at every school. Under this condition every matching is $\env$-free, so every stable rule, in particular $\DAI$, satisfies minimality. This condition does not require the stable matching to be unique.

The second benchmark is agreement among schools on the teachers' priorities. The schools have a \emph{common priority order} over $I$ if there is a strict order $>$ on $I$ such that $i_1>_s i_2$ if and only if $i_1>i_2$, for all $i_1,i_2\in I$ and $s\in S$. A common priority order over the teachers does not restrict the positions of rejected applicants, so envy counts can be positive; minimality of $\DAI$ then follows from uniqueness of the stable matching.

\begin{proposition}\label{prop:common}
Suppose all schools have a common priority order over $I$. Then every preference profile has a unique stable matching. Consequently, $\DAI$ satisfies stability, optimality, and minimality.
\end{proposition}

Example~\ref{ex:elimination} has a common priority order: both schools rank $i_1$ above $i_2$, so the stable matching is unique at every profile, although at the displayed profile the unique stable matching has one $\env$ pair. Neither benchmark is necessary for minimality of $\DAI$, as Example~\ref{ex:constant} will show. The next subsection identifies all priority and capacity structures under which $\DAI$ satisfies minimality.

\subsection{A characterization by priority cycles}\label{subsec:characterization}

We seek a condition on priorities and capacities that ensures minimality of $\DAI$ at every preference profile. A failure requires a stable reassignment that reduces envy. The following definition describes a possible cycle of replacements without referring to preference reports or to an existing matching.

\begin{definition}\label{def:cycle}
A \emph{priority cycle} consists of distinct schools $s_1,\ldots,s_n$ and distinct teachers $i_1,\ldots,i_n$, with $n\geq2$, satisfying
\begin{equation}\label{eq:cycleorder}
 i_{\ell-1}>_{s_\ell}i_\ell\qquad(\ell=1,\ldots,n),
\end{equation}
where $i_0:=i_n$. We write the priority cycle as $(s_1,\ldots,s_n;i_1,\ldots,i_n)$. Teacher $i_\ell$ is the \emph{departing teacher} at $s_\ell$, and $i_{\ell-1}$ is the \emph{entrant} at $s_\ell$. Put $T:=\{i_1,\ldots,i_n\}$. The cycle is \emph{outsider-crossing} if
\begin{equation}\label{eq:crossing}
 i_{\ell-1}>_{s_\ell}j>_{s_\ell}i_\ell
\end{equation}
for some $\ell\in\{1,\ldots,n\}$ and some $j\in J$.
The cycle is \emph{capacity-feasible} if, at each $s_\ell$, the $q_{s_\ell}-1$ seats other than the one taken by the entrant can be filled by distinct teachers outside $T$, each outranking the departing teacher at the school where she is placed. Formally, there must be pairwise disjoint sets $F_1,\ldots,F_n\subseteq I\setminus T$ such that
\begin{equation}\label{eq:stayers}
 \card{F_\ell}=q_{s_\ell}-1
 \qquad\text{and}\qquad
 i>_{s_\ell}i_\ell\ \ \ \text{ for all $i\in F_\ell$ and all $\ell\in\{1,\ldots,n\}$.}
\end{equation}
\end{definition}

\medskip

The cycle moves $i_\ell$ from $s_\ell$ to $s_{\ell+1}$, with $s_{n+1}:=s_1$, while keeping $F_\ell$ at $s_\ell$:
\begin{equation}\label{eq:localchange}
 F_\ell\cup\{i_\ell\}\quad\longrightarrow\quad F_\ell\cup\{i_{\ell-1}\}.
\end{equation}
The entrant has higher priority than the departing teacher, so by the nesting property~\eqref{eq:nesting} the replacement cannot increase any rejected applicant's count at $s_\ell$, and a crossing strictly reduces the count of the crossed applicant. Capacity feasibility ensures that the other occupants of $s_\ell$ also outrank the departing teacher. Thus she cannot have justified envy at her former school after the change, even if she prefers her former school.

The three requirements of Definition~\ref{def:cycle}, the cycle inequalities~\eqref{eq:cycleorder}, the crossing condition~\eqref{eq:crossing}, and the capacity requirement~\eqref{eq:stayers}, involve only priorities and capacities. Whether $\DAI$ satisfies minimality can therefore be decided from school priorities and capacities alone, without computing stable matchings or comparing envy counts at any preference profile in $\mathcal{P}$.

\begin{theorem}\label{thm:main}
The rule $\DAI$ satisfies minimality if and only if there is no capacity-feasible outsider-crossing priority cycle.
In particular, a rule satisfying stability, optimality, and minimality exists if and only if there is no capacity-feasible outsider-crossing priority cycle.
\end{theorem}

By Proposition~\ref{prop:DA}, the rule in the second assertion of Theorem~\ref{thm:main} must be $\DAI$. The characterization is uniform over preferences: absence of a capacity-feasible outsider-crossing priority cycle ensures compatibility at every profile, whereas the presence of such a cycle produces a conflict at some profile, not necessarily at all profiles. Teachers' preferences are not known when priorities are designed, so every profile has to be considered: the characterization identifies the priority structures under which $\DAI$ can be used without conflict with minimality, whatever preferences are reported.

Example~\ref{ex:conflict} contains a capacity-feasible outsider-crossing priority cycle. The schools $s_1,s_2$ and the teachers $i_1,i_2$ satisfy the cycle inequalities~\eqref{eq:cycleorder} with $n=2$ and $i_0=i_2$, that is, $i_2>_{s_1}i_1$ and $i_1>_{s_2}i_2$. The comparison at $s_1$ crosses $j_1$, that is, $i_2>_{s_1}j_1>_{s_1}i_1$, so the crossing condition~\eqref{eq:crossing} holds with $\ell=1$. Moreover, since each school has one seat, $q_{s_1}-1=q_{s_2}-1=0$, so the capacity requirement~\eqref{eq:stayers} holds with $F_1=F_2=\varnothing$. Therefore, by Theorem~\ref{thm:main}, stability, optimality, and minimality are incompatible in Example~\ref{ex:conflict}.

To see why a capacity-feasible outsider-crossing priority cycle creates a conflict, place the teachers as in the original assignment on the left-hand side of~\eqref{eq:localchange}, that is, assign $F_\ell\cup\{i_\ell\}$ to each cycle school $s_\ell$ and the other teachers to the remaining seats.
 Let each cycle teacher rank her original school first and her destination second, and let every other teacher rank her assigned school first. Then $\DAI$ selects the original assignment. The assignment on the right-hand side of~\eqref{eq:localchange} is stable because each cycle teacher's former school is occupied entirely by higher-priority teachers, and that assignment has less envy because of the crossing condition~\eqref{eq:crossing}.

Conversely, suppose that a matching $\nu$ stable at $\succ_I$ has less envy than $\DAI(\succ_I)$. Take any teacher $i$ whose assignment differs between the two matchings, and let $s:=\DAI(\succ_I)(i)$ be her school under $\DAI(\succ_I)$. She prefers $s$ to $\nu(i)$, so stability of $\nu$ requires every teacher assigned to $s$ under $\nu$ to outrank her at $s$. Because both matchings fill all seats, the movements decompose into cycles of schools. The total count falls, and no cycle increases it, so some cycle decreases it; a decrease requires the crossing of a rejected applicant, and, at the schools of that cycle, the seats other than those taken by the entrants are occupied by teachers satisfying the capacity requirement.

\begin{remark}\label{rem:ergin}
An Ergin cycle on $K$ consists of two distinct schools $s_1,s_2$
and three distinct agents $k_1,k_2,k_3\in K$ satisfying
\[
  k_1 >_{s_1} k_2 >_{s_1} k_3
  \qquad\text{and}\qquad
  k_3 >_{s_2} k_1,
\]
together with two disjoint sets of other agents, one consisting of
$q_{s_1}-1$ agents ranked above $k_2$ at $s_1$ and the other of
$q_{s_2}-1$ agents ranked above $k_1$ at $s_2$
\citep[Definition~1]{Ergin2002}.
Every capacity-feasible outsider-crossing priority cycle yields a
generalized cycle on $K$ as defined in
\citet[Appendix~A.1]{Ergin2002}. By the lemma of
\citet[p.~2495]{Ergin2002}, proved in \citet[Section~4]{Narita2021},
the existence of a generalized cycle implies the existence of an Ergin
cycle. Thus Ergin-acyclicity on $K$ implies the condition of
Theorem~\ref{thm:main}. The converse fails in general.
\end{remark}

\subsection{Constant applicant counts}\label{subsec:constant}

We provide an example of priorities without outsider-crossing cycles. Priorities have \emph{constant applicant counts} if, for each teacher $i\in I$, the number of rejected applicants ranked above $i$ is the same at every school, that is, there is an integer $a_i\geq0$ with
\begin{equation}\label{eq:constant}
 \card{\{j\in J:j>_s i\}}=a_i \ \ \text{for all $s\in S$}.
\end{equation}
The condition arises when every school compares a teacher with the rejected applicants by one common criterion, such as the score in the hiring examination or years of service, while ranking by school-specific needs the teachers between whom the common criterion places no rejected applicant. In that case, the set of applicants ranked above a given teacher is the same at every school, and so is its size.

Each $a_i$ may be any integer between $0$ and $\card{J}$, and different teachers may have different values; the condition requires only that $a_i$ not depend on the school. Schools may order teachers with equal counts differently. Teachers with different counts, however, are ordered in the same way at every school: a teacher with fewer rejected applicants above her is ranked above a teacher with more at every school. Indeed, if $a_{i_1}<a_{i_2}$ and $i_2>_s i_1$ at some $s\in S$, then the nesting property~\eqref{eq:nesting} gives $\{j\in J:j>_s i_2\}\subseteq\{j\in J:j>_s i_1\}$ and hence $a_{i_2}\leq a_{i_1}$, a contradiction; so $i_1>_s i_2$ at every $s\in S$.

\begin{corollary}\label{cor:constant}
Suppose that priorities have constant applicant counts. Then no outsider-crossing priority cycle exists, every full assignment has exactly $\sum_{i\in I}a_i$ $\env$ pairs, and $\DAI$ satisfies stability, optimality, and minimality.
\end{corollary}

The following example shows that constant applicant counts permit positive envy and several stable matchings, and that the two deferred acceptance outcomes can differ although their counts agree.

\begin{example}\label{ex:constant}
There are two schools, each with one seat, two teachers $i_1$ and $i_2$, and a rejected applicant $j$. Let
\[
\begin{array}{r@{\;:\;}l@{\qquad}r@{\;:\;}l}
 >_{s_1}&j>i_2>i_1,&\succ_{i_1}&s_1\succ s_2,\\
 >_{s_2}&j>i_1>i_2,&\succ_{i_2}&s_2\succ s_1.
\end{array}
\]
Here $a_{i_1}=a_{i_2}=1$, so every full assignment has two $\env$ pairs. The schools disagree on the teachers' priorities, and $j$ outranks both teachers at both schools, so neither benchmark of Section~\ref{subsec:sufficient} applies. Both full assignments are stable at the displayed profile: under $\DAI(\succ_I)$ each teacher is at her top-ranked school, and under $\DAS(\succ_I)$, which reverses the two assignments, each school holds its highest-priority teacher in $I$. Thus the two deferred acceptance outcomes differ although their envy counts agree.
\end{example}

\subsection{Unit capacities}\label{subsec:unit}

When each school has one seat, the capacity requirement~\eqref{eq:stayers} is void, i.e., no seats remain to be filled by nonmoving teachers. The characterization then reduces to a two-school condition.

\begin{theorem}\label{thm:unit}
Suppose $q_s=1$ for every $s\in S$. Then $\DAI$ satisfies minimality if and only if there are no schools $s,s'\in S$, teachers $i_1,i_2\in I$, and rejected applicant $j\in J$ with
\begin{equation}\label{eq:reversal}
 i_2>_s j>_s i_1\qquad\text{and}\qquad i_1>_{s'}i_2.
\end{equation}
\end{theorem}

Example~\ref{ex:conflict} contains a reversal~\eqref{eq:reversal} such that $i_2>_{s_1}j_1>_{s_1}i_1$ and $i_1>_{s_2}i_2$. A reversal~\eqref{eq:reversal} yields the priority cycle $(s,s';i_1,i_2)$, which is outsider-crossing at $s$ and, under unit capacities, capacity-feasible. Conversely, every outsider-crossing priority cycle contains a reversal (Lemma~\ref{lem:reversal} in Appendix~\ref{app:prelim}). The absence of a reversal is a separation condition on priorities in the sense that whenever a rejected applicant is ranked between two teachers at one school, every other school ranks the two teachers in the same order.\footnote{In the notation of Remark~\ref{rem:ergin}, set
$(s_1,s_2)=(s,s')$ and $(k_1,k_2,k_3)=(i_2,j,i_1)$.
The strict inequalities in~\eqref{eq:reversal} ensure the required
distinctness (Appendix~\ref{app:unit}), and both sets of other agents
are empty because $q_s=q_{s'}=1$. Thus a reversal as
in~\eqref{eq:reversal} is precisely an Ergin cycle on $K$
whose middle agent $k_2$ is a rejected applicant and whose other
two agents $k_1$ and $k_3$ are teachers.} Under general capacities, Appendix~\ref{app:cut} shows that this separation condition remains sufficient, though not necessary, for minimality of $\DAI$.

\section{Conclusion}\label{sec:conclusion}

When hiring precedes assignment, stability protects priorities within the employed group but does not resolve the justified envy of applicants excluded from employment. Teacher-proposing deferred acceptance maximizes their applicant--school envy counts among stable matchings, while school-proposing deferred acceptance minimizes them. Teacher optimality and minimality are therefore compatible exactly when the applicant--school counts are invariant across the stable set.

The priority-cycle characterization identifies when compatibility holds throughout the preference domain. A failure of compatibility requires both a priority improvement crossing a rejected applicant and enough higher-priority teachers to fill the seats that the entering teachers do not take. Under unit capacities, the condition of the priority-cycle characterization reduces to the absence of a two-school reversal. Even when compatibility fails, the stable envy minimizers admit a unique teacher-best selection, as the lattice results in Appendix~\ref{app:lattice} establish.

The analysis takes hiring as given and protects employment, rather than guaranteeing each incumbent a position at least as good as her initial school assignment. Endogenous hiring would change both the participants and the applicants whose envy is evaluated. Allowing unacceptable schools would also affect full assignment and make rejected applicants' school preferences relevant. These extensions, which would change how employment protection interacts with stability and the justified envy of~outsiders, are left for future research.

\section*{Funding}
Kuramochi acknowledges financial support from JST SPRING, Japan Grant Number JPMJSP2179. Nakamura acknowledges financial support from JSPS KAKENHI Grant Number JP24K16334. The funders had no role in the study design, the analysis, the writing of the article, or the decision to submit it for publication.

\section*{Declaration of generative AI and AI-assisted technologies in the manuscript preparation process}
During the preparation of this work, the authors used GPT (Astra 6.2), Claude (Opus 5.5 and Fable 5.2) to refine the wording and structure of the English prose, assist with the literature review, and help check the theoretical results. After using these tools, the authors carefully reviewed and edited the content as needed and take full responsibility for the content of the published article.

\appendix
\section*{Appendix}
\numberwithin{equation}{section}

\section{Omitted proofs}\label{app:proofs}
\subsection{\texorpdfstring{Preliminaries}{Preliminaries}}\label{app:prelim}

We first state the comparison used in Proposition~\ref{prop:extrema} and in the main theorem.

\begin{lemma}\label{lem:comparison}
Fix ${\succ_I}\in\mathcal P$. Let $\mu$ and $\nu$ be matchings stable at $\succ_I$ such that $\mu(i)\succsim_i\nu(i)$ for every $i\in I$. If $i_1\in I$ satisfies $\nu(i_1)\neq\mu(i_1)$, then
\begin{equation}\label{eq:allfinal}
 i_2>_{\mu(i_1)}i_1\qquad\text{for every }i_2\in\nu^{-1}(\mu(i_1)).
\end{equation}
Moreover, $\card{E_{j,s}(\nu)}\leq\card{E_{j,s}(\mu)}$ for every $(j,s)\in J\times S$.
\end{lemma}
\begin{proof}
Since every stable matching is a full assignment, both $\mu$ and $\nu$ are full assignments, so $\mu(i),\nu(i)\in S$ for every $i\in I$.

\emph{Proof of~\eqref{eq:allfinal}.} Take any $i_1\in I$ with $\nu(i_1)\neq\mu(i_1)$, and put $s:=\mu(i_1)$. The hypothesis $\mu(i_1)\succsim_{i_1}\nu(i_1)$ together with $\mu(i_1)\neq\nu(i_1)$ gives $s\succ_{i_1}\nu(i_1)$. Take any $i_2\in\nu^{-1}(s)$; then $i_2\neq i_1$, because $\nu(i_1)\neq s$. If $i_1>_s i_2$ held, then $\nu(i_2)=s\in S$, $i_1>_{\nu(i_2)}i_2$, and $\nu(i_2)\succ_{i_1}\nu(i_1)$, so $i_1$ would have justified envy toward $i_2$, contradicting the stability of $\nu$. Hence $i_2>_s i_1$. As $i_2\in\nu^{-1}(s)$ was arbitrary and $s=\mu(i_1)$, the inequality $i_2>_s i_1$ for every $i_2\in\nu^{-1}(s)$ is~\eqref{eq:allfinal}.

\emph{Proof of the second assertion.} Take any $s\in S$ and $j\in J$. By the definition~\eqref{eq:coordinate} of $E_{j,s}(\cdot)$,
\[
 \card{E_{j,s}(\mu)}=\card{\{i\in\mu^{-1}(s):j>_s i\}},
\]
and likewise for $\nu$. Put $R_s:=\mu^{-1}(s)\cap\nu^{-1}(s)$, the set of teachers assigned to $s$ under both matchings; $D_s:=\mu^{-1}(s)\setminus\nu^{-1}(s)$, the set of teachers assigned to $s$ under $\mu$ but not under $\nu$; and $B_s:=\nu^{-1}(s)\setminus\mu^{-1}(s)$, the set of teachers assigned to $s$ under $\nu$ but not under $\mu$. Then $\mu^{-1}(s)$ is the disjoint union of $R_s$ and $D_s$, and $\nu^{-1}(s)$ is the disjoint union of $R_s$ and $B_s$. Both matchings fill $s$, so $\card{\mu^{-1}(s)}=q_s=\card{\nu^{-1}(s)}$, and hence $\card{D_s}=q_s-\card{R_s}=\card{B_s}$. Splitting each count according to these disjoint unions,
\[
\begin{aligned}
 \card{E_{j,s}(\mu)}&=\card{\{i\in R_s:j>_s i\}}+\card{\{i\in D_s:j>_s i\}},\\
 \card{E_{j,s}(\nu)}&=\card{\{i\in R_s:j>_s i\}}+\card{\{i\in B_s:j>_s i\}}.
\end{aligned}
\]
Subtracting the first equality from the second cancels the common term:
\[
 \card{E_{j,s}(\nu)}-\card{E_{j,s}(\mu)}
 =\card{\{i\in B_s:j>_s i\}}-\card{\{i\in D_s:j>_s i\}}.
\]
Choose a bijection $\sigma:D_s\to B_s$, which exists because $\card{D_s}=\card{B_s}$. Every $i\in D_s$ satisfies $\mu(i)=s\neq\nu(i)$, so the occupant condition~\eqref{eq:allfinal} applies to $i$ and gives $\sigma(i)>_s i$, because $\mu(i)=s$ and $\sigma(i)\in\nu^{-1}(s)$. Then
\[
 \card{\{i\in B_s:j>_s i\}}
 =\card{\{i\in D_s:j>_s\sigma(i)\}}
 \leq\card{\{i\in D_s:j>_s i\}},
\]
the equality holds because $\sigma$ is a bijection, and the inequality holds because the set on the left is contained in the set on the right: if $i\in D_s$ satisfies $j>_s\sigma(i)$, then $j>_s\sigma(i)>_s i$ gives $j>_s i$. Therefore $\card{E_{j,s}(\nu)}-\card{E_{j,s}(\mu)}\leq0$, which is the second assertion.
\end{proof}

The following lemma holds for arbitrary capacities. It is used in the proofs of Theorem~\ref{thm:unit} (Appendix~\ref{app:unit}) and Corollary~\ref{cor:cut} (Appendix~\ref{app:cut}).

\begin{lemma}\label{lem:reversal}
If an outsider-crossing priority cycle exists, then there are schools $s,s'\in S$, teachers $i_1,i_2\in I$, and a rejected applicant $j\in J$ with
\[
 i_2>_s j>_s i_1\qquad\text{and}\qquad i_1>_{s'}i_2,
\]
that is, satisfying~\eqref{eq:reversal}.
\end{lemma}
\begin{proof}
Let $(s_1,\ldots,s_n;i_1,\ldots,i_n)$ be an outsider-crossing priority cycle, with the crossing $i_{m-1}>_{s_m}j>_{s_m}i_m$~\eqref{eq:crossing} at index $m$ and applicant $j$. We show that two schools $s,s'$ and two teachers of the cycle, together with $j$, form a reversal~\eqref{eq:reversal}. The method is to take $s$ to be the crossed school and to follow the cycle from the crossing: the first cycle teacher ranked above $j$ at $s$ and her predecessor on the cycle form the required pair, because the predecessor is below $j$ at $s$ by the choice of the first teacher and above the first teacher at the school the predecessor enters by the cycle inequalities~\eqref{eq:cycleorder}. A cyclic shift of the indices preserves the cycle inequalities~\eqref{eq:cycleorder}, so we may assume $m=1$:
\[
 i_n>_{s_1}j>_{s_1}i_1.
\]
Let $\ell$ be the smallest element of the set $\{r\in\{1,\ldots,n\}:i_r>_{s_1}j\}$, which is nonempty because $i_n>_{s_1}j$. Since $j>_{s_1}i_1$, $i_1>_{s_1}j$ fails, so $\ell\geq2$. By the choice of $\ell$, $i_{\ell-1}>_{s_1}j$ fails, so $j>_{s_1}i_{\ell-1}$. Together with the cycle inequality~\eqref{eq:cycleorder} at $s_\ell$,
\[
 i_\ell>_{s_1}j>_{s_1}i_{\ell-1},\qquad
 i_{\ell-1}>_{s_\ell}i_\ell.
\]
Since $\ell\geq2$, the schools $s_1,s_\ell$ are distinct, as are the teachers $i_{\ell-1},i_\ell$. Hence the two displayed relations form a reversal~\eqref{eq:reversal}, in which the cycle schools $s_1$ and $s_\ell$ take the places of $s$ and $s'$, and the cycle teachers $i_{\ell-1}$ and $i_\ell$ take the places of the teachers ranked below and above the rejected applicant at $s$, respectively.
\end{proof}

\subsection{\texorpdfstring{Proof of Proposition~\ref{prop:extrema}}{Proof of Proposition 3}}\label{app:extrema}

\begin{proof}
Take any ${\succ_I}\in\mathcal P$ and any matching $\mu$ stable at $\succ_I$. By Proposition~\ref{prop:DA} and \citet[Theorem~5.8]{RothSotomayor1990}, $\DAI(\succ_I)$ and $\DAS(\succ_I)$ are stable at $\succ_I$. By the teacher optimality of $\DAI$ \citep{GaleShapley1962} and the teacher pessimality of $\DAS$ \citep[Corollary~5.30]{RothSotomayor1990}, stated as~\eqref{eq:teacher-extremes}, $\DAI(\succ_I)(i)\succsim_i\mu(i)$ and $\mu(i)\succsim_i\DAS(\succ_I)(i)$ for every $i\in I$. Lemma~\ref{lem:comparison} applied to the pair $(\DAI(\succ_I),\mu)$ gives $\card{E_{j,s}(\mu)}\leq\card{E_{j,s}(\DAI(\succ_I))}$, and applied to the pair $(\mu,\DAS(\succ_I))$ gives $\card{E_{j,s}(\DAS(\succ_I))}\leq\card{E_{j,s}(\mu)}$, for every $(j,s)\in J\times S$. The two inequalities together are~\eqref{eq:bounds}. Since the sets $E_{j,s}(\cdot)$ partition $E(\cdot)$, summing the bounds~\eqref{eq:bounds} over $(j,s)\in J\times S$ gives the assertion about total counts.
\end{proof}

\subsection{\texorpdfstring{Proof of Corollary~\ref{cor:invariance}}{Proof of Corollary 1}}\label{app:invariance}

\begin{proof}
Fix ${\succ_I}\in\mathcal P$.

\emph{(i)$\Leftrightarrow$(iii).} Summing the bounds~\eqref{eq:bounds} over $(j,s)\in J\times S$ gives
\[
 \card{E(\DAS(\succ_I))}\leq\card{E(\mu)}\leq\card{E(\DAI(\succ_I))}
\]
for every matching $\mu$ stable at $\succ_I$. Thus $\DAS(\succ_I)$ attains the minimum of $\card{E(\cdot)}$ over the stable matchings, so~(i) holds if and only if $\card{E(\DAI(\succ_I))}=\card{E(\DAS(\succ_I))}$, which is~(iii).

\emph{(iii)$\Rightarrow$(ii).} Suppose~(iii). Since the sets $E_{j,s}(\cdot)$ partition $E(\cdot)$, the count $\card{E(\DAI(\succ_I))}$ is the sum of the coordinates $\card{E_{j,s}(\DAI(\succ_I))}$ over $(j,s)\in J\times S$, and likewise for $\DAS(\succ_I)$, so
\begin{equation}\label{eq:sumzero}
 \sum_{s\in S}\sum_{j\in J}\bigl[\card{E_{j,s}(\DAI(\succ_I))}-\card{E_{j,s}(\DAS(\succ_I))}\bigr]
 =\card{E(\DAI(\succ_I))}-\card{E(\DAS(\succ_I))}=0.
\end{equation}
By the left-hand bound $\card{E_{j,s}(\DAS(\succ_I))}\leq\card{E_{j,s}(\mu)}$ in~\eqref{eq:bounds} with $\mu=\DAI(\succ_I)$, which is stable at $\succ_I$ by Proposition~\ref{prop:DA}, the difference $\card{E_{j,s}(\DAI(\succ_I))}-\card{E_{j,s}(\DAS(\succ_I))}$ is nonnegative for every $(j,s)\in J\times S$. If it is positive for some $(j_1,s_1)\in J\times S$, then, because it is nonnegative at every $(j,s)\in J\times S$,
\[
\begin{aligned}
 &\sum_{(j,s)\in J\times S}\bigl[\card{E_{j,s}(\DAI(\succ_I))}-\card{E_{j,s}(\DAS(\succ_I))}\bigr]\\
 &\qquad\geq\card{E_{j_1,s_1}(\DAI(\succ_I))}-\card{E_{j_1,s_1}(\DAS(\succ_I))}>0,
\end{aligned}
\]
contradicting~\eqref{eq:sumzero}. Hence, for every $(j,s)\in J\times S$, the difference is $0$, that is, $\card{E_{j,s}(\DAI(\succ_I))}=\card{E_{j,s}(\DAS(\succ_I))}$. Now take any matching $\mu$ stable at $\succ_I$. By the bounds~\eqref{eq:bounds},
\[
 \card{E_{j,s}(\DAS(\succ_I))}\leq\card{E_{j,s}(\mu)}\leq\card{E_{j,s}(\DAI(\succ_I))}=\card{E_{j,s}(\DAS(\succ_I))},
\]
so $\card{E_{j,s}(\mu)}=\card{E_{j,s}(\DAI(\succ_I))}$ for every $(j,s)$. Thus any two matchings stable at $\succ_I$ have the same count at every $(j,s)$, which is~(ii).

\emph{(ii)$\Rightarrow$(iii).} Suppose~(ii). Then $\card{E_{j,s}(\DAI(\succ_I))}=\card{E_{j,s}(\DAS(\succ_I))}$ for every $(j,s)\in J\times S$, and summing over $(j,s)$ gives~(iii).
\end{proof}

\subsection{\texorpdfstring{Proof of Proposition~\ref{prop:common}}{Proof of Proposition 4}}\label{app:common}

\begin{proof}
Let $>$ be the common priority order over $I$, so that $i_1>_s i_2$ if and only if $i_1>i_2$, for all $i_1,i_2\in I$ and $s\in S$. \emph{Uniqueness.} We apply Theorem~7.3 of \citet{haeringer2009constrained} to the school choice problem with students $I$, schools $S$, capacities $(q_s)_{s\in S}$, and the priority structure $(>_s)_{s\in S}$ restricted to $I$, identifying $s_0$ with each teacher's outside option. Take any ${\succ_I}\in\mathcal P$; in this school choice problem, $\succ_I$ is a profile of the students' strict preferences in which every school is acceptable to every student. Stability in the sense of \citet{haeringer2009constrained} consists of individual rationality, non-wastefulness, and no justified envy. Individual rationality holds at every matching, because every school is acceptable and $s_0$ is the outside option; non-wastefulness is condition~(i) of Definition~\ref{def:stable}; and no justified envy is condition~(ii). Hence the matchings stable in that sense at $\succ_I$ are exactly the matchings stable at $\succ_I$. A weak X-cycle in the sense of \citet{haeringer2009constrained} requires distinct $s,s'\in S$ and $i_1,i_2\in I$ with $i_1>_s i_2$ and $i_2>_{s'}i_1$. Under the common priority order these give $i_1>i_2$ and $i_2>i_1$, which is impossible, so no weak X-cycle exists. By Theorem~7.3 of \citet{haeringer2009constrained}, exactly one matching is stable at $\succ_I$. By Proposition~\ref{prop:DA}, $\DAI(\succ_I)$ is stable at $\succ_I$, so it is the unique stable matching.

\emph{The axioms.} Stability and optimality of $\DAI$ are Proposition~\ref{prop:DA}. For minimality, let $g$ be a stable rule; then $g(\succ_I)$ is stable at $\succ_I$, so $g(\succ_I)=\DAI(\succ_I)$ and $\card{E(\DAI(\succ_I))}=\card{E(g(\succ_I))}$.
\end{proof}

\subsection{\texorpdfstring{Proof of Theorem~\ref{thm:main}}{Proof of Theorem 1}}\label{app:main}

\begin{proof}
Suppose first that $(s_1,\ldots,s_n;i_1,\ldots,i_n)$ is a capacity-feasible outsider-crossing priority cycle. By Definition~\ref{def:cycle}, the cycle satisfies $i_{\ell-1}>_{s_\ell}i_\ell$ for $\ell=1,\ldots,n$, with $i_0:=i_n$; there is an index $m\in\{1,\ldots,n\}$ such that $i_{m-1}>_{s_m}j>_{s_m}i_m$ for some rejected applicant $j\in J$; and there are pairwise disjoint sets $F_1,\ldots,F_n\subseteq I\setminus T$, where $T=\{i_1,\ldots,i_n\}$ is the set of teachers on the cycle, with $\card{F_\ell}=q_{s_\ell}-1$ and $i>_{s_\ell}i_\ell$ for every $i\in F_\ell$, for every $\ell$. Fix $m$ and $F_1,\ldots,F_n$ accordingly. We show that $\DAI$ fails minimality. Minimality of $\DAI$ requires $\card{E(\DAI(\succ_I))}\leq\card{E(\nu)}$ for every ${\succ_I}\in\mathcal P$ and every matching $\nu$ stable at $\succ_I$; it suffices therefore to construct a profile ${\succ_I}\in\mathcal P$ and a matching $\nu$ stable at $\succ_I$ with $\card{E(\nu)}<\card{E(\DAI(\succ_I))}$. To do so, we define two full assignments $\mu$ and $\nu$ that place $F_\ell$ at $s_\ell$ for every $\ell$ and agree on every teacher outside $T$, with $\mu(i_\ell)=s_\ell$ and $\nu(i_\ell)=s_{\ell+1}$, where $s_{n+1}:=s_1$. We choose preferences under which every teacher ranks her school under $\mu$ first, so that $\DAI$ selects $\mu$, and show that $\nu$ is stable and has fewer $\env$ pairs.

Since $F_\ell\subseteq I\setminus T$ and $\card{F_\ell}=q_{s_\ell}-1$, each of $F_\ell\cup\{i_\ell\}$ and $F_\ell\cup\{i_{\ell-1}\}$ has exactly $q_{s_\ell}$ elements. The sets $F_1\cup\{i_1\},\ldots,F_n\cup\{i_n\}$ are pairwise disjoint, and so are $F_1\cup\{i_0\},\ldots,F_n\cup\{i_{n-1}\}$, because the $F_\ell$ are pairwise disjoint and the teachers $i_1,\ldots,i_n$ are distinct and lie outside every $F_\ell$. Define two assignments on the cycle schools by
\[
 \mu^{-1}(s_\ell)=F_\ell\cup\{i_\ell\},\qquad
 \nu^{-1}(s_\ell)=F_\ell\cup\{i_{\ell-1}\}
 \qquad(\ell=1,\ldots,n).
\]
The two displays assign the same teachers, namely the members of $T\cup\bigcup_\ell F_\ell$, who number $\sum_{\ell}q_{s_\ell}$; so, as $\card{I}=C$, the remaining $C-\sum_\ell q_{s_\ell}$ teachers fill the capacities of the schools outside the cycle exactly. Assign the remaining teachers to the schools outside the cycle identically under $\mu$ and $\nu$; both $\mu$ and $\nu$ are then full assignments.

Let the preference orders be
\[
\begin{array}{r@{\;:\;}l@{\qquad}l}
 \succ_{i_\ell}&s_\ell\succ s_{\ell+1}\succ\cdots&(\ell=1,\ldots,n),\\
 \succ_i&\mu(i)\succ\cdots&(i\in I\setminus T),
\end{array}
\]
where $s_{n+1}:=s_1$ and $\cdots$ lists the remaining schools in any strict order, followed by $s_0$. In the first line the two named schools are distinct, because $n\geq2$ and $s_1,\ldots,s_n$ are distinct; in the second, $\mu(i)=\nu(i)$. The orders $\succ_i$, $i\in I$, form a profile ${\succ_I}\in\mathcal P$. Every teacher ranks her school under $\mu$ first, so each school $s$ receives exactly $q_s$ first applications, no rejection occurs, and $\DAI(\succ_I)=\mu$.

The matching $\nu$ is a full assignment, so $\card{\nu^{-1}(s)}=q_s$ for every $s\in S$, and $\nu$ is non-wasteful. Every teacher outside $T$ receives her top-ranked school and so prefers no school to her assignment. A cycle teacher $i_\ell$ receives $s_{\ell+1}$, her second-ranked school, and prefers only $s_\ell$ to $s_{\ell+1}$; every $i\in\nu^{-1}(s_\ell)=F_\ell\cup\{i_{\ell-1}\}$ satisfies $i>_{s_\ell}i_\ell$: for $i=i_{\ell-1}$ this is the cycle inequality $i_{\ell-1}>_{s_\ell}i_\ell$, and for $i\in F_\ell$ it is the requirement imposed on $F_\ell$. Hence $i_\ell>_{s_\ell}i$ fails for every $i\in\nu^{-1}(s_\ell)$, so $i_\ell$ has justified envy toward no teacher assigned to $s_\ell$, the only school she prefers to $\nu(i_\ell)$. Hence no teacher has justified envy at $\nu$, and $\nu$, being non-wasteful, is stable at $\succ_I$.

The two assignments agree outside $T$, and $\mu(i_\ell)=s_\ell$, $\nu(i_\ell)=s_{\ell+1}$, so the counting identity $\card{E(\mu)}=\sum_{i\in I}\card{\{j\in J:j>_{\mu(i)}i\}}$, applied to $\nu$ and to $\mu$, gives
\begin{equation}\label{eq:cycledelta}
\begin{aligned}
 \card{E(\nu)}-\card{E(\mu)}
 &=\sum_{\ell=1}^n\Bigl[\card{\{j\in J:j>_{s_{\ell+1}}i_\ell\}}-\card{\{j\in J:j>_{s_\ell}i_\ell\}}\Bigr]\\
 &=\sum_{\ell=1}^n\Bigl[\card{\{j\in J:j>_{s_\ell}i_{\ell-1}\}}-\card{\{j\in J:j>_{s_\ell}i_\ell\}}\Bigr].
\end{aligned}
\end{equation}
The second equality follows by shifting the summation index, the indices being cyclic. For every $\ell$, since $i_{\ell-1}>_{s_\ell}i_\ell$, the nesting property~\eqref{eq:nesting} gives $\{j\in J:j>_{s_\ell}i_{\ell-1}\}\subseteq\{j\in J:j>_{s_\ell}i_\ell\}$, so every summand $\card{\{j\in J:j>_{s_\ell}i_{\ell-1}\}}-\card{\{j\in J:j>_{s_\ell}i_\ell\}}$ of the last sum is at most $0$. For the index $m$ fixed above, take a rejected applicant $j\in J$ with $i_{m-1}>_{s_m}j>_{s_m}i_m$. Then $j>_{s_m}i_m$, while $j>_{s_m}i_{m-1}$ fails because $i_{m-1}>_{s_m}j$; hence the inclusion at $s_m$ is strict, and the summand with index $m$ is negative. A sum of terms each at most $0$, one of which is negative, is negative, so $\card{E(\nu)}-\card{E(\mu)}<0$. Thus $\card{E(\nu)}<\card{E(\DAI(\succ_I))}$ with $\nu$ stable at $\succ_I$, as required.

Conversely, suppose that $\DAI$ fails minimality, so that $\card{E(\DAI(\succ_I))}\leq\card{E(\nu)}$ fails for some ${\succ_I}\in\mathcal P$ and some matching $\nu$ stable at $\succ_I$. Fix such $\succ_I$ and $\nu$, and put $\mu:=\DAI(\succ_I)$, so that $\card{E(\nu)}<\card{E(\mu)}$. We decompose the moves from $\mu$ to $\nu$ into cycles of schools and show that a cycle responsible for the decrease in the count is a capacity-feasible outsider-crossing priority cycle. Since $\mu$ is stable at $\succ_I$ by Proposition~\ref{prop:DA}, $\nu$ is stable at $\succ_I$, and $\mu(i)\succsim_i\nu(i)$ for every $i\in I$ by the teacher optimality of $\DAI$ \citep{GaleShapley1962}, Lemma~\ref{lem:comparison} applies to $(\mu,\nu)$: every teacher $i_1$ with $\nu(i_1)\neq\mu(i_1)$, a \emph{mover}, satisfies the occupant condition~\eqref{eq:allfinal}, that is, $i_2>_{\mu(i_1)}i_1$ for every $i_2\in\nu^{-1}(\mu(i_1))$.

Both $\mu$ and $\nu$ are stable at $\succ_I$, hence full assignments, so $\mu(i),\nu(i)\in S$ for every $i\in I$ and both fill every seat. Let $M:=\{i\in I:\nu(i)\neq\mu(i)\}$ be the set of movers, and let $G$ be the directed multigraph with vertex set $S$ and edge set $M$, the edge $i$ going from $\mu(i)$ to $\nu(i)$ (Figure~\ref{fig:multigraph}).
\begin{figure}[H]
\centering
\begin{tikzpicture}[>=stealth,every node/.style={font=\small},school/.style={circle,draw,minimum size=8mm,inner sep=0pt}]
 \node[school] (s1) at (0,0) {$s_1$};
 \node[school] (s2) at (3.2,0) {$s_2$};
 \node[school] (s3) at (1.6,2.4) {$s_3$};
 \node[school] (s4) at (6.4,0) {$s_4$};
 \draw[->,thick] (s1) -- node[below] {$i_1$} (s2);
 \draw[->,thick] (s2) -- node[right] {$i_2$} (s3);
 \draw[->,thick] (s3) -- node[left] {$i_3$} (s1);
 \draw[->,thick] (s2) to[bend left=25] node[above] {$i_4$} (s4);
 \draw[->,thick] (s4) to[bend left=25] node[below] {$i_5$} (s2);
\end{tikzpicture}
\caption{The directed multigraph $G$ in the proof of Theorem~\ref{thm:main}, for a case with four schools and five movers. Vertices are schools, and the edge $i$ goes from $\mu(i)$ to $\nu(i)$. Every vertex has out-degree equal to in-degree, and the edge set is partitioned into the simple directed cycles $Z_1=(s_1,s_2,s_3;i_1,i_2,i_3)$ and $Z_2=(s_2,s_4;i_4,i_5)$. By the occupant condition, the entrants $i_1$ and $i_5$ at $s_2$ outrank the departing teachers $i_2$ and $i_4$ at $s_2$.}
\label{fig:multigraph}
\end{figure}
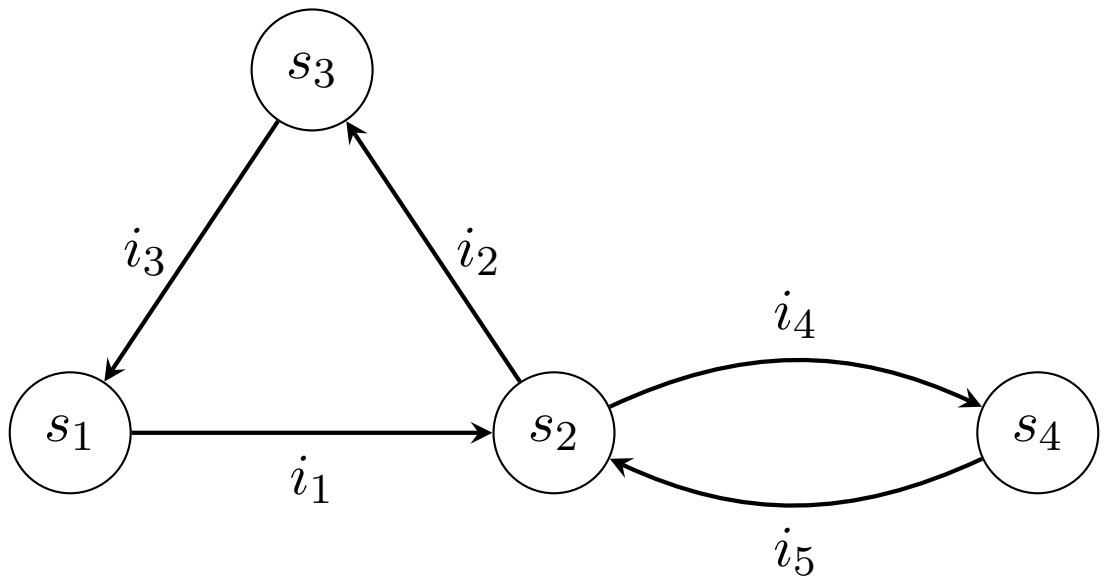

A loop is an edge from a vertex to itself; in $G$, a loop would be a mover $i$ with $\mu(i)=\nu(i)$. Since $\mu(i)\neq\nu(i)$ for every $i\in M$, $G$ has no loops. For every $s\in S$, the edges leaving $s$ form the set $\mu^{-1}(s)\setminus\nu^{-1}(s)$ and the edges entering $s$ form the set $\nu^{-1}(s)\setminus\mu^{-1}(s)$; since $\card{\mu^{-1}(s)}=q_s=\card{\nu^{-1}(s)}$,
\[
 \card{\mu^{-1}(s)\setminus\nu^{-1}(s)}
 =q_s-\card{\mu^{-1}(s)\cap\nu^{-1}(s)}
 =\card{\nu^{-1}(s)\setminus\mu^{-1}(s)},
\]
so every vertex of $G$ has out-degree equal to in-degree. We use the following result.
\begin{veblentheorem}[{\citealp[Theorem~6.8.1]{BangJensenGutin2001}}]
In a directed multigraph without loops in which every vertex has out-degree equal to in-degree, the edge set is partitioned into the edge sets of simple directed cycles, each with at least two vertices.
\end{veblentheorem}
\citet{BangJensenGutin2001} state this result for digraphs, which have no two edges with the same tail and the same head, and derive it from Euler's theorem \citep[Theorem~1.6.3]{BangJensenGutin2001}, which they state for directed multigraphs, leaving the derivation as an exercise \citep[Exercise~6.44]{BangJensenGutin2001}. The derivation, which splits a closed Euler trail of each component into cycles, does not use the absence of such edges, so the result holds as stated above. Since $G$ has no loops and every vertex of $G$ has out-degree equal to in-degree, Veblen's theorem partitions $M$ into the edge sets of simple directed cycles of $G$, each with at least two vertices.

Take any cycle $Z$ of the partition. Write $s_1,\ldots,s_n$ for the distinct schools on $Z$ and $i_1,\ldots,i_n$ for the movers labelling the edges of $Z$, indexed so that $\mu(i_\ell)=s_\ell$ and $\nu(i_\ell)=s_{\ell+1}$, with $i_0:=i_n$ and $s_{n+1}:=s_1$; the teachers $i_1,\ldots,i_n$ are distinct because distinct edges carry distinct movers, and $n\geq2$. Since $i_{\ell-1}\in\nu^{-1}(s_\ell)$ and $\mu(i_\ell)=s_\ell\neq\nu(i_\ell)$, the occupant condition for the mover $i_\ell$ gives $i_{\ell-1}>_{s_\ell}i_\ell$, so $(s_1,\ldots,s_n;i_1,\ldots,i_n)$ is a priority cycle.
Write $M_Z:=\{i_1,\ldots,i_n\}$ for the set of movers on $Z$, and define the contribution of $Z$ by
\[
\begin{aligned}
 c(Z)&:=\sum_{i\in M_Z}\Bigl[\card{\{j\in J:j>_{\nu(i)}i\}}-\card{\{j\in J:j>_{\mu(i)}i\}}\Bigr]\\
 &=\sum_{\ell=1}^n\Bigl[\card{\{j\in J:j>_{s_\ell}i_{\ell-1}\}}-\card{\{j\in J:j>_{s_\ell}i_\ell\}}\Bigr],
\end{aligned}
\]
where the equality follows from $\mu(i_\ell)=s_\ell$ and $\nu(i_\ell)=s_{\ell+1}$ by shifting the summation index, the indices being cyclic. The number $n$ of schools on $Z$, which equals the number of movers on $Z$, depends on $Z$ and need not equal the number $\card{I}$ of all teachers. Since $i_{\ell-1}>_{s_\ell}i_\ell$, the nesting property~\eqref{eq:nesting} gives $\{j\in J:j>_{s_\ell}i_{\ell-1}\}\subseteq\{j\in J:j>_{s_\ell}i_\ell\}$ for every $\ell$, so every summand of $c(Z)$ is at most $0$; hence $c(Z)\leq0$.

Let $\mathcal Z$ be the set of cycles of the partition, so that $\{M_Z\}_{Z\in\mathcal Z}$ is a partition of $M$. Then
\[
\begin{aligned}
 \card{E(\nu)}-\card{E(\mu)}
 &=\sum_{i\in I}\Bigl[\card{\{j\in J:j>_{\nu(i)}i\}}-\card{\{j\in J:j>_{\mu(i)}i\}}\Bigr]\\
 &=\sum_{i\in M}\Bigl[\card{\{j\in J:j>_{\nu(i)}i\}}-\card{\{j\in J:j>_{\mu(i)}i\}}\Bigr]\\
 &=\sum_{Z\in\mathcal Z}\sum_{i\in M_Z}\Bigl[\card{\{j\in J:j>_{\nu(i)}i\}}-\card{\{j\in J:j>_{\mu(i)}i\}}\Bigr]
 =\sum_{Z\in\mathcal Z}c(Z),
\end{aligned}
\]
the first equality by the counting identity $\card{E(\mu)}=\sum_{i\in I}\card{\{j\in J:j>_{\mu(i)}i\}}$, applied to $\nu$ and to $\mu$, the second because $\nu(i)=\mu(i)$ for every $i\in I\setminus M$, the third because $\{M_Z\}_{Z\in\mathcal Z}$ is a partition of $M$, and the last by the definition of $c(Z)$. Since $\card{E(\nu)}-\card{E(\mu)}<0$ and $c(Z)\leq0$ for every $Z\in\mathcal Z$, some $Z\in\mathcal Z$ has $c(Z)<0$; and since $c(Z)$ is a sum of $n$ terms each at most $0$, some index $m$ satisfies
\[
 \card{\{j\in J:j>_{s_m}i_{m-1}\}}<\card{\{j\in J:j>_{s_m}i_m\}}.
\]
Fix $Z$ and $m$ accordingly. The set on the left is a subset of the set on the right, by $i_{m-1}>_{s_m}i_m$ and the nesting property, and has fewer elements, so some $j\in J$ satisfies $j>_{s_m}i_m$ and not $j>_{s_m}i_{m-1}$; hence $i_{m-1}>_{s_m}j$, and so $i_{m-1}>_{s_m}j>_{s_m}i_m$. The cycle $Z$ is outsider-crossing.

For the cycle $Z$ put $F_\ell:=\nu^{-1}(s_\ell)\setminus\{i_{\ell-1}\}$ for $\ell=1,\ldots,n$. The sets $\nu^{-1}(s_1),\ldots,\nu^{-1}(s_n)$ are pairwise disjoint and each has $q_{s_\ell}$ elements, one of which is $i_{\ell-1}$, so the $F_\ell$ are pairwise disjoint with $\card{F_\ell}=q_{s_\ell}-1$. The sets $F_1,\ldots,F_n$ contain no teacher of $Z$: $i_{\ell-1}$ has been removed, and every other cycle teacher $i_r$ has $\nu(i_r)=s_{r+1}\neq s_\ell$, the indices being cyclic. Finally, since $\mu(i_\ell)=s_\ell\neq\nu(i_\ell)$, the occupant condition for the mover $i_\ell$ gives $i>_{s_\ell}i_\ell$ for every $i\in\nu^{-1}(s_\ell)$, hence for every $i\in F_\ell\subseteq\nu^{-1}(s_\ell)$. For the cycle $Z$, the set $T=\{i_1,\ldots,i_n\}$ of Definition~\ref{def:cycle} is $M_Z$. Thus $F_1,\ldots,F_n$ are pairwise disjoint subsets of $I\setminus T$ with $\card{F_\ell}=q_{s_\ell}-1$ and $i>_{s_\ell}i_\ell$ for every $i\in F_\ell$, for every $\ell$: $Z$ is~capacity-feasible.

The second assertion of Theorem~\ref{thm:main} follows immediately from the first. By Proposition~\ref{prop:DA}, a rule satisfies stability and optimality if and only if it is $\DAI$. If no capacity-feasible outsider-crossing priority cycle exists, then $\DAI$ satisfies minimality by the first assertion, and $\DAI$ satisfies the other two axioms, so a rule satisfying all three exists. Conversely, a rule satisfying all three must be $\DAI$, so $\DAI$ satisfies minimality, and the first assertion excludes a capacity-feasible outsider-crossing priority~cycle.
\end{proof}

\subsection{\texorpdfstring{Proof of Corollary~\ref{cor:constant}}{Proof of Corollary 2}}\label{app:constant}

\begin{proof}
Suppose that priorities have constant applicant counts~\eqref{eq:constant}, with the integers $a_i$, $i\in I$. We show, in turn, that no outsider-crossing priority cycle exists, that every full assignment has exactly $\sum_{i\in I}a_i$ $\env$ pairs, and that $\DAI$ satisfies the three axioms.

\emph{No outsider-crossing priority cycle.} Suppose, for contradiction, that an outsider-crossing priority cycle $(s_1,\ldots,s_n;i_1,\ldots,i_n)$ exists, with the crossing condition~\eqref{eq:crossing} holding at index $m$. For every $\ell$, the cycle inequality~\eqref{eq:cycleorder} and the nesting property~\eqref{eq:nesting} give $\{j\in J:j>_{s_\ell}i_{\ell-1}\}\subseteq\{j\in J:j>_{s_\ell}i_\ell\}$, hence, by the constant applicant counts~\eqref{eq:constant},
\[
 a_{i_{\ell-1}}=\card{\{j\in J:j>_{s_\ell}i_{\ell-1}\}}\leq\card{\{j\in J:j>_{s_\ell}i_\ell\}}=a_{i_\ell}\qquad(\ell=1,\ldots,n).
\]
Since $i_0=i_n$, the $n$ inequalities form the chain $a_{i_n}\leq a_{i_1}\leq\cdots\leq a_{i_n}$, whose two ends coincide; hence $a_{i_{\ell-1}}=a_{i_\ell}$ for every $\ell$. In particular the two sets displayed above for $\ell=m$ have the same number of elements, and a subset of a finite set with the same number of elements equals it: $\{j\in J:j>_{s_m}i_{m-1}\}=\{j\in J:j>_{s_m}i_m\}$. But the crossing at index $m$ gives a rejected applicant $j$ with $i_{m-1}>_{s_m}j>_{s_m}i_m$, and this $j$ belongs to the second set, since $j>_{s_m}i_m$, and not to the first, since $i_{m-1}>_{s_m}j$, a contradiction.

\emph{The count.} Take any full assignment $\mu$. Then $\mu(i)\in S$ for every $i\in I$, so $\card{\{j\in J:j>_{\mu(i)}i\}}=a_i$, and the counting identity~\eqref{eq:count} gives $\card{E(\mu)}=\sum_{i\in I}a_i$.

\emph{The axioms.} Stability and optimality of $\DAI$ are Proposition~\ref{prop:DA}. Since no outsider-crossing priority cycle exists, no capacity-feasible one exists either, and Theorem~\ref{thm:main} gives minimality of~$\DAI$.
\end{proof}

\subsection{\texorpdfstring{Proof of Theorem~\ref{thm:unit}}{Proof of Theorem 2}}\label{app:unit}

Theorem~\ref{thm:unit} follows from Theorem~\ref{thm:main} once the condition of Theorem~\ref{thm:main} and that of Theorem~\ref{thm:unit} are shown to be equivalent under unit capacities. The implication from an outsider-crossing priority cycle to a reversal~\eqref{eq:reversal} is Lemma~\ref{lem:reversal} (Appendix~\ref{app:prelim}).

\begin{proof}
Suppose $q_s=1$ for every $s\in S$. By Theorem~\ref{thm:main}, $\DAI$ satisfies minimality if and only if no capacity-feasible outsider-crossing priority cycle exists. It therefore suffices to show that a capacity-feasible outsider-crossing priority cycle exists if and only if a reversal~\eqref{eq:reversal} exists.

Suppose first that a reversal $i_2>_s j>_s i_1$ and $i_1>_{s'}i_2$~\eqref{eq:reversal} holds for $s,s'\in S$, $i_1,i_2\in I$, and $j\in J$. We show that $(s,s';i_1,i_2)$ is a capacity-feasible outsider-crossing priority cycle. Since $i_2>_s j>_s i_1$, we have $i_2>_s i_1$, so $i_1\neq i_2$, and $s\neq s'$ because $i_2>_s i_1$ and $i_1>_{s'}i_2$ cannot both hold at one school. With $s_1:=s$ and $s_2:=s'$, so that $i_0=i_2$, the cycle inequalities~\eqref{eq:cycleorder} for $n=2$ read $i_2>_s i_1$ and $i_1>_{s'}i_2$, so $(s,s';i_1,i_2)$ is a priority cycle. The cycle $(s,s';i_1,i_2)$ is outsider-crossing, by $i_2>_s j>_s i_1$. Under unit capacities, $q_{s_\ell}-1=0$, so $F_1=F_2=\varnothing$ satisfy the capacity requirement~\eqref{eq:stayers} and are pairwise disjoint; hence $(s,s';i_1,i_2)$ is capacity-feasible.

Conversely, suppose that a capacity-feasible outsider-crossing priority cycle exists. Since the cycle is outsider-crossing, Lemma~\ref{lem:reversal} yields a reversal~\eqref{eq:reversal}.
\end{proof}

\subsection{\texorpdfstring{Proof of Corollary~\ref{cor:cut}}{Proof of Corollary 3}}\label{app:cut}

If $i_2>_s j>_s i_1$, then $i_2>_s i_1$, so $i_1\neq i_2$; and for distinct teachers, $i_1>_{s'}i_2$ is the negation of $i_2>_{s'}i_1$. Hence the absence of a reversal~\eqref{eq:reversal} is equivalent to the following \emph{separation condition}: any separation of two teachers by a rejected applicant at one school is respected at every school,
\begin{equation}\label{eq:cut}
 i_2>_s j>_s i_1\quad\Longrightarrow\quad i_2>_{s'}i_1
 \qquad(s,s'\in S,\ j\in J,\ i_1,i_2\in I).
\end{equation}
The separation condition~\eqref{eq:cut} allows schools to disagree about teachers who lie on the same side of every separation by a rejected applicant. The sufficiency of the separation condition~\eqref{eq:cut} extends to general capacities.

\begin{corollary}\label{cor:cut}
Suppose that $i_2>_s j>_s i_1$ implies $i_2>_{s'}i_1$ for all $s,s'\in S$, $j\in J$, and $i_1,i_2\in I$, that is, that the separation condition~\eqref{eq:cut} holds. Then $\DAI$ satisfies minimality, whatever the capacities~are.
\end{corollary}

\begin{proof}
Suppose that the separation condition~\eqref{eq:cut} holds, and suppose, for contradiction, that an outsider-crossing priority cycle exists. Lemma~\ref{lem:reversal}, which uses neither the capacities nor capacity feasibility, yields $s,s'\in S$, $i_1,i_2\in I$, and $j\in J$ with $i_2>_s j>_s i_1$ and $i_1>_{s'}i_2$. By the separation condition~\eqref{eq:cut}, $i_2>_{s'}i_1$, which contradicts $i_1>_{s'}i_2$. Hence no outsider-crossing priority cycle exists, capacity-feasible or not, and Theorem~\ref{thm:main} gives minimality of $\DAI$. The capacities were not used.
\end{proof}

With general capacities, the separation condition~\eqref{eq:cut} is not necessary: a reversal~\eqref{eq:reversal} need not extend to a capacity-feasible cycle, because the capacity requirement~\eqref{eq:stayers} may leave no admissible teacher for a remaining seat.\footnote{Let $q_{s_1}=2$, $q_{s_2}=1$, $I=\{i_1,i_2,i_3\}$, and $J=\{j\}$, with $>_{s_1}\colon i_2>j>i_1>i_3$ and $>_{s_2}\colon i_1>i_2>i_3>j$. Then $i_2>_{s_1}j>_{s_1}i_1$ and $i_1>_{s_2}i_2$, so the instance $i_2>_{s_1}j>_{s_1}i_1\Rightarrow i_2>_{s_2}i_1$ of the separation condition~\eqref{eq:cut} fails. A priority cycle must use both schools, and $s_1$ and $s_2$ must rank the two cycle teachers in opposite orders; the only pair ranked in opposite orders is $i_1,i_2$, with $i_2$ the entrant at $s_1$. Capacity feasibility would require $F_1=\{i_3\}$ with $i_3>_{s_1}i_1$, which fails, so Theorem~\ref{thm:main} gives minimality of $\DAI$.}

\section{Lattice structure of the envy counts}\label{app:lattice}

Fix ${\succ_I}\in\mathcal P$ and let $\mathcal S$ be the set of matchings stable at $\succ_I$. Order $\mathcal S$ by teacher preferences: $\mu\succeq_I\nu$ if $\mu(i)\succsim_i\nu(i)$ for every $i\in I$. For $\mu,\nu\in\mathcal S$ define $\mu\vee\nu$ and $\mu\wedge\nu$, each assigning a school to every $i\in I$, by
\[
 (\mu\vee\nu)(i):=\begin{cases}\mu(i)&\text{if }\mu(i)\succsim_i\nu(i),\\ \nu(i)&\text{otherwise,}\end{cases}
 \qquad
 (\mu\wedge\nu)(i):=\begin{cases}\nu(i)&\text{if }\mu(i)\succsim_i\nu(i),\\ \mu(i)&\text{otherwise.}\end{cases}
\]
That is, each teacher receives the better of her two assignments under $\mu\vee\nu$ and the worse under $\mu\wedge\nu$. By the lattice theorem for the college admissions model with responsive preferences, $\mu\vee\nu$ and $\mu\wedge\nu$ are stable at $\succ_I$, so $(\mathcal S,\succeq_I)$ is a lattice with join $\vee$ and meet $\wedge$ \citep[Theorem~5.31 and Corollary~5.32]{RothSotomayor1990}.

For $\mu\in\mathcal S$ let $e(\mu):=(\card{E_{j,s}(\mu)})_{(j,s)\in J\times S}$ be the vector of the counts $\card{E_{j,s}(\mu)}$, one for each pair $(j,s)\in J\times S$, and let $\mathcal E:=\{e(\mu):\mu\in\mathcal S\}$.

\begin{proposition}\label{prop:lattice}
For all $\mu,\nu\in\mathcal S$ and $(j,s)\in J\times S$,
\begin{equation}\label{eq:envy-lattice}
\begin{aligned}
 \card{E_{j,s}(\mu\vee\nu)}&=\max\{\card{E_{j,s}(\mu)},\card{E_{j,s}(\nu)}\},\\
 \card{E_{j,s}(\mu\wedge\nu)}&=\min\{\card{E_{j,s}(\mu)},\card{E_{j,s}(\nu)}\}.
\end{aligned}
\end{equation}
Consequently, $\mathcal E$ is a finite distributive lattice under componentwise maximum and minimum, and $e:\mathcal S\to\mathcal E$ is a lattice homomorphism. In particular, the counts are monotone: for all $\mu,\nu\in\mathcal S$ with $\mu\succeq_I\nu$, $\card{E_{j,s}(\nu)}\leq\card{E_{j,s}(\mu)}$ for every $(j,s)\in J\times S$, and $\card{E(\nu)}\leq\card{E(\mu)}$.
\end{proposition}
\begin{proof}
Take any $\mu,\nu\in\mathcal S$ and any $s\in S$. With teachers as students and schools as colleges, \citet[p.~164]{RothSotomayor1990} define two assignments, which are $\mu\wedge\nu$ and $\mu\vee\nu$ in our notation. The first assignment, $\mu\wedge\nu$, gives every school $s$ whichever of the two sets $\mu^{-1}(s)$ and $\nu^{-1}(s)$ is better for the school, and every teacher the worse of her two assignments. The second assignment, $\mu\vee\nu$, gives every school $s$ whichever of the two sets is worse for the school, and every teacher the better of her two assignments. Both are matchings by Theorem~5.31 of \citet{RothSotomayor1990}, so a teacher is assigned to $s$ exactly when she belongs to the set given to $s$. Hence each of $(\mu\vee\nu)^{-1}(s)$ and $(\mu\wedge\nu)^{-1}(s)$ equals $\mu^{-1}(s)$ or $\nu^{-1}(s)$.

We now derive the lattice identities~\eqref{eq:envy-lattice}. By the definition~\eqref{eq:coordinate}, $E_{j,s}(\cdot)$ depends on a matching only through the set of teachers assigned to $s$. Hence, for every $j\in J$, each of $\card{E_{j,s}(\mu\vee\nu)}$ and $\card{E_{j,s}(\mu\wedge\nu)}$ equals $\card{E_{j,s}(\mu)}$ or $\card{E_{j,s}(\nu)}$. By the definitions of $\vee$ and $\wedge$, $\mu\vee\nu\succeq_I\mu$, $\mu\vee\nu\succeq_I\nu$, $\mu\succeq_I\mu\wedge\nu$, and $\nu\succeq_I\mu\wedge\nu$, so Lemma~\ref{lem:comparison} gives $\card{E_{j,s}(\mu\vee\nu)}\geq\max\{\card{E_{j,s}(\mu)},\card{E_{j,s}(\nu)}\}$ and $\card{E_{j,s}(\mu\wedge\nu)}\leq\min\{\card{E_{j,s}(\mu)},\card{E_{j,s}(\nu)}\}$. Since $\card{E_{j,s}(\mu\vee\nu)}$ equals one of $\card{E_{j,s}(\mu)}$ and $\card{E_{j,s}(\nu)}$ and is at least their maximum, it equals their maximum; likewise, $\card{E_{j,s}(\mu\wedge\nu)}$ equals their minimum. This is~\eqref{eq:envy-lattice}.

Next, by~\eqref{eq:envy-lattice}, $\mathcal E$ is closed under componentwise maximum and minimum, so it is a lattice under the componentwise order, with these operations as join and meet. Since maximum and minimum satisfy the distributive laws on integers, these laws also hold componentwise on $\mathcal E$; hence $\mathcal E$ is distributive. It is finite because it is the image of the finite set $\mathcal S$ under $e$. Equation~\eqref{eq:envy-lattice} also shows that $e$ preserves joins and meets.

Finally, if $\mu\succeq_I\nu$, then Lemma~\ref{lem:comparison} gives $\card{E_{j,s}(\nu)}\leq\card{E_{j,s}(\mu)}$ for every $(j,s)\in J\times S$, and, as the sets $E_{j,s}(\cdot)$ partition $E(\cdot)$, summing over $(j,s)$ gives $\card{E(\nu)}\leq\card{E(\mu)}$.
\end{proof}

\bigskip

Since the sets $E_{j,s}(\mu)$, $(j,s)\in J\times S$, partition $E(\mu)$, the total count is $\card{E(\mu)}=\sum_{(j,s)\in J\times S}\card{E_{j,s}(\mu)}$, so, for all $\mu,\nu\in\mathcal S$, the lattice identities~\eqref{eq:envy-lattice} and the equality $\max\{a,b\}+\min\{a,b\}=a+b$ for all integers $a,b$ give
\[
\begin{aligned}
 \card{E(\mu\vee\nu)}+\card{E(\mu\wedge\nu)}
 &=\sum_{(j,s)\in J\times S}\bigl(\max\{\card{E_{j,s}(\mu)},\card{E_{j,s}(\nu)}\}+\min\{\card{E_{j,s}(\mu)},\card{E_{j,s}(\nu)}\}\bigr)\\
 &=\sum_{(j,s)\in J\times S}\bigl(\card{E_{j,s}(\mu)}+\card{E_{j,s}(\nu)}\bigr),
\end{aligned}
\]
that is,
\begin{equation}\label{eq:envy-modularity}
 \card{E(\mu\vee\nu)}+\card{E(\mu\wedge\nu)}=\card{E(\mu)}+\card{E(\nu)}.
\end{equation}
By the monotonicity in Proposition~\ref{prop:lattice}, the count does not decrease as teachers are made better off. The next corollary describes how far teachers can be made better off without raising the count. Among the stable matchings that minimize the count, one is best for every teacher, and a stable matching minimizes the count exactly when no teacher prefers it to that best one.

\begin{corollary}\label{cor:minimizer-interval}
Let $\mathcal S_{\min}:=\{\mu\in\mathcal S:\card{E(\mu)}\leq \card{E(\nu)}\text{ for every }\nu\in\mathcal S\}$ be the set of stable matchings that minimize the count. Then the following hold.
\begin{enumerate}[label=(\alph*)]
\item There is a unique $\mu^*\in\mathcal S_{\min}$ such that $\mu^*\succeq_I\mu$ for every $\mu\in\mathcal S_{\min}$.
\item For every $\mu\in\mathcal S$, $\mu\in\mathcal S_{\min}$ if and only if $\mu^*\succeq_I\mu$. Equivalently,
\begin{equation}\label{eq:minimizer-interval}
 \mathcal S_{\min}=\{\mu\in\mathcal S:\mu^*\succeq_I\mu\succeq_I\DAS(\succ_I)\}.
\end{equation}
\item $\mu^*=\DAI(\succ_I)$ if and only if the equivalent conditions of Corollary~\ref{cor:invariance} hold.
\end{enumerate}
\end{corollary}
\begin{proof}
\emph{Proof of (a).} The lattice $(\mathcal S,\succeq_I)$, with join $\vee$ and meet $\wedge$, is finite, as $I$ and $S$ are finite, and nonempty, as $\DAI(\succ_I)\in\mathcal S$ by Proposition~\ref{prop:DA}. We use the following result.

\begin{topkisresult}
Suppose that $X$ is a finite nonempty lattice, with join $\vee$ and meet $\wedge$, and that $f$ is a real-valued function on $X$ that is supermodular on $X$, that is, $f(x')+f(x'')\leq f(x'\vee x'')+f(x'\wedge x'')$ for all $x',x''\in X$. Then the set of maximizers of $f$ on $X$ has a greatest element.
\end{topkisresult}

By~\eqref{eq:envy-modularity}, $-\card{E(\mu)}-\card{E(\nu)}=-\card{E(\mu\vee\nu)}-\card{E(\mu\wedge\nu)}$ for all $\mu,\nu\in\mathcal S$, so the function that maps each $\mu\in\mathcal S$ to $-\card{E(\mu)}$ is supermodular on $\mathcal S$, and, by the definition of $\mathcal S_{\min}$, its set of maximizers on $\mathcal S$ is $\mathcal S_{\min}$. By \citet[Corollary~2.7.1(a)]{Topkis1998}, $\mathcal S_{\min}$ has a greatest element $\mu^*$ in $(\mathcal S,\succeq_I)$, that is, $\mu^*\in\mathcal S_{\min}$ and $\mu^*\succeq_I\mu$ for every $\mu\in\mathcal S_{\min}$. To show that $\mu^*$ is unique, suppose that $\mu^{**}\in\mathcal S_{\min}$ also satisfies $\mu^{**}\succeq_I\mu$ for every $\mu\in\mathcal S_{\min}$. Since $\mu^*$ and $\mu^{**}$ both belong to $\mathcal S_{\min}$, $\mu^*\succeq_I\mu^{**}$ and $\mu^{**}\succeq_I\mu^*$, so $\mu^*(i)\succsim_i\mu^{**}(i)\succsim_i\mu^*(i)$ for every $i\in I$. Since $\succ_i$ is strict, $\mu^*(i)=\mu^{**}(i)$.

\emph{Proof of (b).} Take any $\mu\in\mathcal S$. If $\mu\in\mathcal S_{\min}$, then $\mu^*\succeq_I\mu$ by (a). Conversely, suppose that $\mu^*\succeq_I\mu$. Since $\mu^*$ and $\mu$ belong to $\mathcal S$, the monotonicity in Proposition~\ref{prop:lattice} gives $\card{E(\mu)}\leq\card{E(\mu^*)}$. Since $\mu^*\in\mathcal S_{\min}$, the definition of $\mathcal S_{\min}$ gives $\card{E(\mu^*)}\leq\card{E(\nu)}$ for every $\nu\in\mathcal S$. Hence $\card{E(\mu)}\leq\card{E(\nu)}$ for every $\nu\in\mathcal S$, so $\mu\in\mathcal S_{\min}$ by the definition of $\mathcal S_{\min}$. For~\eqref{eq:minimizer-interval}, the teacher pessimality of $\DAS$ in~\eqref{eq:teacher-extremes}, $\mu(i)\succsim_i\DAS(\succ_I)(i)$ for every $\mu\in\mathcal S$ and every $i\in I$, gives $\mu\succeq_I\DAS(\succ_I)$ for every $\mu\in\mathcal S$ by the definition of $\succeq_I$. Hence, for every $\mu\in\mathcal S$, $\mu^*\succeq_I\mu$ holds if and only if $\mu^*\succeq_I\mu\succeq_I\DAS(\succ_I)$ holds, and the first statement of (b) gives~\eqref{eq:minimizer-interval}.

\emph{Proof of (c).} Statement~(i) of Corollary~\ref{cor:invariance} says that $\card{E(\DAI(\succ_I))}\leq\card{E(\mu)}$ for every $\mu\in\mathcal S$. Since $\DAI(\succ_I)\in\mathcal S$ by Proposition~\ref{prop:DA}, statement~(i) holds if and only if $\DAI(\succ_I)\in\mathcal S_{\min}$. If $\mu^*=\DAI(\succ_I)$, then $\DAI(\succ_I)\in\mathcal S_{\min}$ by (a), so statement~(i) holds. Conversely, if statement~(i) holds, then $\DAI(\succ_I)\in\mathcal S_{\min}$, and the teacher optimality of $\DAI$ in~\eqref{eq:teacher-extremes}, $\DAI(\succ_I)(i)\succsim_i\mu(i)$ for every $\mu\in\mathcal S$ and every $i\in I$, gives $\DAI(\succ_I)\succeq_I\mu$ for every $\mu\in\mathcal S_{\min}$ by the definition of $\succeq_I$; by the uniqueness in (a), $\mu^*=\DAI(\succ_I)$. By Corollary~\ref{cor:invariance}, statement~(i) is equivalent to statements~(ii) and~(iii), which proves (c).
\end{proof}


\begin{thebibliography}{99}

\bibitem[Abdulkadiro\u{g}lu and S\"{o}nmez(1999)]{AbdulkadirogluSonmez1999}
Abdulkadiro\u{g}lu, A., and S\"{o}nmez, T. (1999).
House allocation with existing tenants.
\emph{Journal of Economic Theory}, 88(2), 233--260.

\bibitem[Abdulkadiro\u{g}lu et~al.(2020)Abdulkadiro\u{g}lu, Che, Pathak, Roth, and Tercieux]{ACPRT2020}
Abdulkadiro\u{g}lu, A., Che, Y.-K., Pathak, P.~A., Roth, A.~E., and Tercieux, O. (2020).
Efficiency, justified envy, and incentives in priority-based matching.
\emph{American Economic Review: Insights}, 2(4), 425--442.

\bibitem[Balinski and S\"{o}nmez(1999)]{BalinskiSonmez1999}
Balinski, M., and S\"{o}nmez, T. (1999).
A tale of two mechanisms: Student placement.
\emph{Journal of Economic Theory}, 84(1), 73--94.

\bibitem[Bang-Jensen and Gutin(2001)]{BangJensenGutin2001}
Bang-Jensen, J., and Gutin, G. (2001).
\emph{Digraphs: Theory, Algorithms and Applications}.
Springer, London.

\bibitem[Bir\'{o} et~al.(2010)Bir\'{o}, Manlove, and Mittal]{BiroManloveMittal2010}
Bir\'{o}, P., Manlove, D.~F., and Mittal, S. (2010).
Size versus stability in the marriage problem.
\emph{Theoretical Computer Science}, 411(16--18), 1828--1841.

\bibitem[Cechl\'{a}rov\'{a} et~al.(2016)Cechl\'{a}rov\'{a}, Fleiner, Manlove, and McBride]{CechlarovaEtAl2016}
Cechl\'{a}rov\'{a}, K., Fleiner, T., Manlove, D.~F., and McBride, I. (2016).
Stable matchings of teachers to schools.
\emph{Theoretical Computer Science}, 653, 15--25.

\bibitem[Combe et~al.(2022)Combe, Tercieux, and Terrier]{CombeEtAl2022}
Combe, J., Tercieux, O., and Terrier, C. (2022).
The design of teacher assignment: Theory and evidence.
\emph{Review of Economic Studies}, 89(6), 3154--3222.

\bibitem[Do{\u g}an and Ehlers(2021)]{DoganEhlers2021}
Do{\u g}an, B., and Ehlers, L. (2021).
Minimally unstable Pareto improvements over deferred acceptance.
\emph{Theoretical Economics}, 16(4), 1249--1279.

\bibitem[Do{\u g}an and Ehlers(2022)]{DoganEhlers2022}
Do{\u g}an, B., and Ehlers, L. (2022).
Robust minimal instability of the top trading cycles mechanism.
\emph{American Economic Journal: Microeconomics}, 14(4), 556--582.

\bibitem[Dubins and Freedman(1981)]{DubinsFreedman1981}
Dubins, L.~E., and Freedman, D.~A. (1981).
Machiavelli and the Gale--Shapley algorithm.
\emph{American Mathematical Monthly}, 88(7), 485--494.

\bibitem[Dur et~al.(2019)Dur, Gitmez, and Y{\i}lmaz]{dur2019school}
Dur, U., Gitmez, A.~A., and Y{\i}lmaz, {\"O}. (2019).
School choice under partial fairness.
\emph{Theoretical Economics}, 14(4), 1309--1346.

\bibitem[Ergin(2002)]{Ergin2002}
Ergin, H.~I. (2002).
Efficient resource allocation on the basis of priorities.
\emph{Econometrica}, 70(6), 2489--2497.

\bibitem[France(2025)]{Arrete2025}
France (2025).
Arr\^et\'e du 17 avril 2025 fixant les modalit\'es d'organisation du concours externe du certificat d'aptitude au professorat de l'enseignement du second degr\'e, article~13.
\emph{Journal officiel de la R\'epublique fran\c{c}aise}, 94, 19 April 2025.
\url{https://www.legifrance.gouv.fr/jorf/id/JORFTEXT000051491230}.
Accessed November 4, 2026.

\bibitem[France(2022)]{CGFP2022}
France (2022).
Code g\'en\'eral de la fonction publique, article~L325-37.
\url{https://www.legifrance.gouv.fr/codes/article_lc/LEGIARTI000044426854}.
Accessed October 21, 2026.

\bibitem[Gale and Shapley(1962)]{GaleShapley1962}
Gale, D., and Shapley, L.~S. (1962).
College admissions and the stability of marriage.
\emph{American Mathematical Monthly}, 69(1), 9--15.

\bibitem[Haeringer and Klijn(2009)]{haeringer2009constrained}
Haeringer, G., and Klijn, F. (2009).
Constrained school choice.
\emph{Journal of Economic Theory}, 144(5), 1921--1947.

\bibitem[Kamada and Kojima(2017)]{KamadaKojima2017}
Kamada, Y., and Kojima, F. (2017).
Stability concepts in matching under distributional constraints.
\emph{Journal of Economic Theory}, 168, 107--142.

\bibitem[Kamada and Kojima(2024)]{KamadaKojima2024}
Kamada, Y., and Kojima, F. (2024).
Fair matching under constraints: Theory and applications.
\emph{Review of Economic Studies}, 91(2), 1162--1199.

\bibitem[Kesten(2010)]{Kesten2010}
Kesten, O. (2010).
School choice with consent.
\emph{Quarterly Journal of Economics}, 125(3), 1297--1348.

\bibitem[Kwon and Shorrer(2026)]{KwonShorrer2026}
Kwon, H., and Shorrer, R.~I. (2026).
Justified-envy-minimal efficient mechanisms for priority-based matching.
\emph{Games and Economic Behavior}, 157, 71--87.

\bibitem[Narita(2021)]{Narita2021}
Narita, Y. (2021).
Comment on ``Efficient resource allocation on the basis of priorities''.
\emph{Econometrica}, 89(4), 15--17.

\bibitem[Pereyra(2013)]{Pereyra2013}
Pereyra, J.~S. (2013).
A dynamic school choice model.
\emph{Games and Economic Behavior}, 80, 100--114.

\bibitem[Roth(1982)]{Roth1982}
Roth, A.~E. (1982).
The economics of matching: Stability and incentives.
\emph{Mathematics of Operations Research}, 7(4), 617--628.

\bibitem[Roth(1986)]{Roth1986}
Roth, A.~E. (1986).
On the allocation of residents to rural hospitals: A general property of two-sided matching markets.
\emph{Econometrica}, 54(2), 425--427.

\bibitem[Roth and Sotomayor(1989)]{RothSotomayor1989}
Roth, A.~E., and Sotomayor, M.~A.~O. (1989).
The college admissions problem revisited.
\emph{Econometrica}, 57(3), 559--570.
\url{https://doi.org/10.2307/1911052}.

\bibitem[Roth and Sotomayor(1990)]{RothSotomayor1990}
Roth, A.~E., and Sotomayor, M.~A.~O. (1990).
\emph{Two-Sided Matching: A Study in Game-Theoretic Modeling and Analysis}.
Cambridge University Press, Cambridge.

\bibitem[Spain(2007)]{RD2007}
Spain (2007).
Real Decreto 276/2007, de 23 de febrero, por el que se aprueba el Reglamento de ingreso, accesos y adquisici\'on de nuevas especialidades en los cuerpos docentes.
\emph{Bolet\'in Oficial del Estado}, 53, 2 March 2007.
\url{https://www.boe.es/buscar/act.php?id=BOE-A-2007-4372}.
Accessed October 21, 2026.

\bibitem[Spain(2010)]{RD2010}
Spain (2010).
Real Decreto 1364/2010, de 29 de octubre, por el que se regula el concurso de traslados de \'ambito estatal entre personal funcionario de los cuerpos docentes.
\emph{Bolet\'in Oficial del Estado}, 263, 30 October 2010.
\url{https://www.boe.es/buscar/act.php?id=BOE-A-2010-16551}.
Accessed October 21, 2026.

\bibitem[Tokyo Metropolitan Board of Education(n.d.)]{tokyoRecruitment}
Tokyo Metropolitan Board of Education (n.d.).
Saiy\=o made no nagare [The recruitment process]. Tokyo Metropolitan Public School Teacher Recruitment Portal [in Japanese].
\url{https://www.kyoinsaiyopr.metro.tokyo.lg.jp/recruit/process.html}.
Accessed October 9, 2026.

\bibitem[Topkis(1998)]{Topkis1998}
Topkis, D.~M. (1998).
\emph{Supermodularity and Complementarity}.
Princeton University Press, Princeton.

\bibitem[Wu and Roth(2018)]{WuRoth2018}
Wu, Q., and Roth, A.~E. (2018).
The lattice of envy-free matchings.
\emph{Games and Economic Behavior}, 109, 201--211.

\bibitem[Yokoi(2020)]{Yokoi2020}
Yokoi, Y. (2020).
Envy-free matchings with lower quotas.
\emph{Algorithmica}, 82(2), 188--211.
\end{thebibliography}
\end{document}